\documentclass[11pt,a4paper]{article}
\pdfoutput=1
\usepackage{jheppub}
\usepackage{amsmath,amssymb,amsfonts}
\usepackage{slashed}
\usepackage{mathrsfs}
\usepackage{comment}
\usepackage{xcolor}
\usepackage{textcomp}
\usepackage{booktabs}
\usepackage{multirow}
\usepackage{MnSymbol}
\usepackage[normalem]{ulem}
\usepackage{tikz}
\usetikzlibrary{decorations.pathmorphing}
\title{Exact Green's Function of a Charged Proca Field in a Constant Magnetic Background}

\author[a,b]{Emerson B. S. Corr\^ea,}
\author[c]{Manuel E. M. Cancino,}
\author[c]{and Angel S\'anchez}

\affiliation[a]{Faculdade de F\'isica, Universidade Federal do Par\'a -- UFPA,\\
66075-110 Bel\'em, PA, Brazil}
\affiliation[b]{Programa de P\'os-Gradua\c{c}\~ao em F\'isica, Universidade Federal do Sul e Sudeste do Par\'a -- Unifesspa,\\
68505-080 Marab\'a, PA, Brazil}
\affiliation[c]{Departamento de Física, Facultad de Ciencias, Universidad Nacional Aut\'onoma de M\'exico,\\
Ciudad de M\'exico 04510, M\'exico}

\emailAdd{ecorreae@ufpa.br}
\emailAdd{emilianomonreal@ciencias.unam.mx}
\emailAdd{ansac@ciencias.unam.mx}

\abstract{ We derive the exact Euclidean Green's function of a charged Proca field in the presence of a constant and homogeneous magnetic background. The construction combines the scalar Ritus basis with a polarization basis that diagonalizes the magnetic coupling acting on the Lorentz indices, thereby separating the orbital Landau dynamics from the spin-one structure. We first obtain the Green's function in the complete vector Ritus space and subsequently impose the covariant Lorenz constraint to identify the physical Proca subspace. The corresponding physical propagator is then expressed in closed proper-time form after performing the Landau-level sum. The Schwinger phase is explicitly factored out, allowing us to identify the translationally invariant part of the propagator. We further extend the construction to a general $R_\xi$ gauge by separating the physical transverse modes from the gauge-dependent scalar-gradient sector, recovering the unitary-gauge propagator in the appropriate limit. Upon analytic continuation to Minkowski spacetime, the resulting tensor structure reproduces the corresponding unitary-gauge propagator and independently confirms the difference from the conventional expression previously identified in the literature. Finally, we apply the physical Green's function to investigate the topology-dependent one-loop mass correction and the thermodynamic phase structure of a magnetized, spatially confined Proca gas.

}


\begin{document}
\maketitle

\section{Introduction}

Quantum fields in strong external magnetic backgrounds play a central role in quantum field theory owing to their relevance to particle physics, astrophysics, and cosmology. Intense magnetic fields are expected to have been present in the early Universe during the electroweak~\cite{Jorel} and QCD phase transitions~\cite{PRD50,Grasso,Andersen}. They are also transiently generated in noncentral relativistic heavy-ion collisions~\cite{Ions,IonsPesados} and occur in compact astrophysical objects such as magnetars~\cite{Turolla2015}. These environments motivate the study of quantum propagation in prescribed electromagnetic backgrounds, where the magnetic field acts nonperturbatively on charged degrees of freedom.

The extreme magnetic fields generated in these scenarios can induce anomalous transport phenomena, such as the Chiral Magnetic Effect (CME), which generates a nondissipative electric current along the magnetic field lines~\cite{Fukushima}. They also give rise to other nontrivial phenomena, including Landau quantization and magnetic modifications of the particle spectrum~\cite{Miransky}. Many of these effects are encoded in the corresponding Green's functions, which describe the propagation properties of charged quantum fields in a prescribed field~\cite{Schwinger}. For this reason, constructing exact propagators in constant electromagnetic backgrounds remains an important theoretical problem.

Two methods have proved particularly useful in this context: Schwinger's proper-time formalism, which provides a nonperturbative representation of propagators~\cite{Schwinger,LivroSch}, and Ritus's eigenfunction method, which diagonalizes the orbital dynamics and makes the Landau-level structure explicit in momentum space~\cite{Ritus,Mexicanos}. More recently, hybrid formulations combining these approaches have proved to be especially effective, since they preserve the exact Landau-level structure while simultaneously yielding compact proper-time representations for propagators in external magnetic fields~\cite{RBEF2024,Correa,PhysRevD.102.096015}.

By contrast, the corresponding problem for a charged massive spin-one field remains considerably less explored. Charged vector degrees of freedom arise naturally in several physical settings, ranging from the electroweak sector, where the charged $W^\pm$ bosons appear as massive vector particles coupled to electromagnetic fields, to effective hadronic models and other low-energy descriptions involving vector mesons or massive gauge excitations~\cite{NielsenOlesen,AmbjornOlesen,Chernodub}. Massive vector fields have also been investigated in the context of quantum field theory in the Rindler wedge as a model of a uniform gravitational field interacting with neutral Proca fields~\cite{Matsas}. In a magnetic background, charged vector fields exhibit a richer structure than their vacuum counterparts because the external field couples not only to the orbital motion but also directly to the polarization degrees of freedom. Consequently, even after the orbital sector has been diagonalized, one must still deal with a nontrivial operator acting on the Lorentz indices of the field. This additional tensorial structure is precisely what makes the Proca problem technically more involved. Furthermore, the gauge choice dependent tensorial structures can become phenomenologically relevant in precision studies. For example, an accurate theoretical determination of the decay-width difference between neutral and charged $\rho$ mesons is required in connection with the precision reached in measurements of the muon's anomalous magnetic moment~\cite{Aguillard, Genaro1, Genaro2}.

The purpose of the present work is to construct the exact Euclidean Green's function of the charged Proca field in a constant and homogeneous magnetic background. Our approach extends the scalar Ritus--Schwinger construction to the spin-one sector by separating the orbital Landau dynamics from the polarization degrees of freedom. The scalar Ritus eigenfunctions diagonalize the Euclidean operator dependent on coordinates, while the magnetic operator acting on the Lorentz indices is diagonalized independently in the vector basis. As a result, the exact Green's function is expressed as a superposition of scalar proper-time kernels weighted by polarization-dependent magnetic eigenvalues. This construction provides a compact representation in which the orbital dynamics is inherited from the scalar theory, whereas the vector structure is entirely encoded in the polarization basis. It also provides a direct and independent construction leading to the Euclidean charged Proca propagator recently obtained in Ref.~\cite{Sanchez}, in which a slight discrepancy in the $W$ boson propagator was found compared to the conventional literature \cite{Mikheev_Book}. In the present paper, the independent Euclidean construction confirms the same difference. We further extend the vector Ritus construction to a general $R_\xi$ gauge within a gauge-theory completion of the massive vector sector. By separating the physical transverse modes from the gauge-dependent scalar-gradient sector, we obtain the corresponding gauge-fixed propagator and recover the unitary-gauge result in the appropriate limit. Owing to its Euclidean formulation, the Green's function obtained here is naturally suited for studying finite-temperature quantum field theory and toroidal compactifications. In the present work, we apply this framework to evaluate the corresponding one-loop mass correction in a constant magnetic background.

The paper is organized as follows. In Sec.~\ref{secII}, we formulate the Euclidean Proca theory in a constant magnetic background and derive the constrained wave operator. In Sec.~\ref{secIII}, we construct the vector Ritus basis and diagonalize the magnetic spin operator. Section~\ref{secIV} is devoted to the construction of the exact Green's function, its proper-time representation, the treatment of the Schwinger phase, and the projection onto the physical Proca subspace. In Sec.~\ref{secV}, we extend the construction to a general $R_\xi$ gauge and obtain the corresponding gauge-fixed propagator. In Sec.~\ref{secVI}, we apply the resulting propagator to a magnetized Proca gas with compactified Euclidean time and longitudinal spatial direction, derive the topology-dependent one-loop mass correction, and examine the resulting phase structure within an effective Ginzburg--Landau mean-field description. Finally, Sec.~\ref{secVII} summarizes our results and discusses possible extensions. Appendices~\ref{app:ritus_properties} to~\ref{app:RxiOperatorProof} provide technical details of the scalar and vector Ritus constructions, the Lorenz constraint, the physical polarization counting, the coordinate-space representation of the physical modes and the operator relations underlying the propagators.

Throughout this contribution, we employ Euclidean coordinates $u^\mu=(\tau,x,y,z)$ and natural units $\hbar=c=k_B=1$.

\section{Charged Proca Field in a Magnetic Background}\label{secII}

In this section, we formulate the Euclidean theory of a charged
massive vector field in a constant magnetic background. Starting
from the quadratic Proca Lagrangian with the magnetic Pauli
coupling, we derive the equation of motion and identify the
covariant Lorenz constraint. We then separate the orbital dynamics
from the magnetic coupling acting on the vector indices, thereby
establishing the scalar eigenvalue problem required for the
construction of the vector Ritus basis in the next section.

\subsection{Euclidean Proca equation in an external magnetic field}

We consider a charged massive vector field propagating in a four-dimensional Euclidean space in the presence of a constant and homogeneous external magnetic field directed along the positive $z$ axis, $\mathbf{B}=B\,\hat{\mathbf{z}}$. In the Landau gauge, the external potential is given by $A_\mu^{\rm ext}=(0,0,Bx,0)$. The Euclidean covariant derivative acting on a field of charge $e$ is defined as $D_\mu=\partial_\mu-ieA_\mu^{\rm ext}$, which satisfies the commutation relation
\begin{equation}
[D_\mu,D_\nu]=-\,ieF_{\mu\nu}.
\label{eq:commutator}
\end{equation}

The dynamics of the charged Proca field is governed by the Euclidean Lagrangian density, complemented by the direct magnetic Pauli coupling required to correctly describe the $g=2$ tree-level gyromagnetic factor of the spin-1 vector boson:

\begin{equation}
\mathcal{L}_E=
\frac12\,W_{\mu\nu}^{\dagger}W_{\mu\nu}
+m_{0}^2W_\mu^{\dagger}W_\mu + ie F_{\mu\nu} W_\mu^{\dagger}W_\nu,
\label{eq:LE}
\end{equation}
where $W_{\mu\nu}=D_\mu W_\nu-D_\nu W_\mu$. Varying Eq.~\eqref{eq:LE} with respect to $W_\mu^\dagger$ yields the Euclidean Proca equation of motion
\begin{equation}
D_\nu W_{\nu\mu}-m_{0}^2W_\mu - ie F_{\mu\nu}W_\nu=0 .
\label{eq:Proca1}
\end{equation}

By expanding the field strength tensor $W_{\nu\mu}$ and commuting the covariant derivatives via Eq.~\eqref{eq:commutator}, Eq.~\eqref{eq:Proca1} can be rewritten as
\begin{equation}
(D^2-m_{0}^2)W_\mu-D_\mu(D\!\cdot\!W) - 2\,ieF_{\mu\nu}W_\nu=0 .
\label{eq:ProcaExpandedFinal}
\end{equation}
This formulation isolates the orbital operator $D^2$ from the matrix-valued spin-magnetic coupling, where the factor $2$ explicitly emerges from the combined contributions of the Lagrangian interaction and the non-commutative structure of the gauge derivatives.

It is worth noting that, while the unperturbed Proca propagator constructed in this section is derived strictly from the quadratic Lagrangian $\mathcal{L}_E$, a more general Lagrangian density for the theory can include a gauge-invariant quartic self-interaction vertex
\begin{equation}
\mathcal{L} = \mathcal{L}_E + \mathcal{L}_{\text{int}}, \qquad \text{with} \qquad \mathcal{L}_{\text{int}} = \frac{\lambda}{4}\left(W_{\mu}^{\dagger}W_{\mu}\right)^{2},
\label{eq:L_total_and_int}
\end{equation}
where $\lambda > 0$ is the dimensionless coupling constant. The quartic interaction does not modify the free propagator derived from the quadratic Lagrangian. Instead, it provides the interaction vertex used to evaluate the one-loop mass correction discussed in Sec.~\ref{secVI}.
Furthermore, the complex massive Proca field considered in the present framework possesses a global \(U(1)\) phase symmetry, under which \(W_\mu\to e^{i\theta}W_\mu\), with \(\theta\) being a constant phase. The quartic self-interaction \((W_\mu^\dagger W_\mu)^2\) is invariant under this transformation and therefore preserves the global \(U(1)\) symmetry of the theory.

\subsection{Proca constraint}

The physical constraints governing the vector field are obtained by taking the covariant divergence of Eq.~(\ref{eq:ProcaExpandedFinal}). By applying $D_\mu$ and the commutation relation given by Eq.~(\ref{eq:commutator}), we obtain
\begin{equation}
D_\mu W_\mu = 0.
\label{eq:ProcaConstraintCorrect}
\end{equation}
Using the Proca constraint (\ref{eq:ProcaConstraintCorrect}) in Eq.~(\ref{eq:ProcaExpandedFinal}) yields the constrained wave equation
\begin{equation}
\mathcal{O}_{\mu\nu} \,W_\nu(u)=0,
\label{eq:constrained_proca}
\end{equation}
where
\begin{eqnarray}
\mathcal{O}_{\mu\nu} \equiv (D^2-m_{0}^2)\delta_{\mu\nu}-\Sigma_{\mu\nu}, \qquad
\Sigma_{\mu\nu}\equiv 2\,ieF_{\mu\nu},
\label{operator}
\end{eqnarray}
which makes explicit the separation between the orbital Landau dynamics and the polarization structure induced by the magnetic field. 
Following this idea, to solve the above equation, we
consider the  ansatz
\begin{equation}
W_\mu(u)=E(u)\,w_\mu ,
\label{eq:Proca_generic_ansatz}
\end{equation}
where $E(u)$ is a scalar function that contains the spacetime dependence of the field, while
$w_\mu$ describes its vector structure.

\subsection{Scalar Eigenfunctions}

The scalar part $E(u)$ of the ansatz~\eqref{eq:Proca_generic_ansatz}
can be determined by solving the eigenvalue problem of the orbital operator
$D^2$,
\begin{equation}
D^2 E(u)=-\,p^2 E(u).
\label{eq:scalar_eigenvalue_problem}
\end{equation}

For our gauge choice, the differential operator $D^2$ reads explicitly as
\begin{equation}
D^2=\nabla_E^2-2\,i\omega x\,\partial_y-\omega^2 x^2,
\label{eq:D2explicit}
\end{equation}
where $\omega\equiv eB$ is the cyclotron frequency and
$\nabla_E^2=\partial_\tau^2+\partial_x^2+\partial_y^2+\partial_z^2$
is the standard four-dimensional Euclidean Laplacian. The corresponding
eigenvalues are~\cite{Correa}
\begin{equation}
p^2=p_\tau^2+p_z^2+\omega(2\ell+1),
\qquad \ell=0,1,2,\cdots\,,
\label{p2}
\end{equation}
where $\ell=0,1,2,\ldots$ denotes the orbital Landau-level index of the scalar Ritus basis. The explicit coordinate representation of the scalar Ritus eigenfunctions is
\begin{equation}
E_{p}(u)
=
\frac{\omega^{1/4}}{\sqrt{(2\pi)^3}}
\exp\!\left[
i\left(
p_{\tau}\tau
+p_{z}z
+\omega\zeta y
\right)
\right]
h_{\ell}\!\left[\sqrt{\omega}(x-\zeta)\right],
\label{eq:RitusExplicit}
\end{equation}

where the quantity $\omega\zeta$ plays the role of the momentum associated with the $y$  direction, and we use the subscript $p$ to collectively label the quantum numbers associated with each eigenmode.

The normalized Hermite functions are defined by

\begin{equation}
h_{\ell}(q)
=
\frac{e^{-q^{2}/2}}
{\sqrt{2^{\ell}\ell!\sqrt{\pi}}}
H_{\ell}(q),
\end{equation}

where $H_{\ell}(q)$ denotes the Hermite polynomial of degree $\ell$. They satisfy the orthonormality and completeness relations~\cite{alemao}

\begin{eqnarray}
\int_{-\infty}^{\infty}
h_{\ell}(q)\,
h_{\ell'}(q)\,
dq
=
\delta_{\ell,\ell\,'}, \qquad
\sum_{\ell=0}^{\infty}
h_{\ell}(q)\,
h_{\ell}(q')
=
\delta(q-q').
\label{eq:HermiteRelations}
\end{eqnarray}

Consequently, the scalar Ritus functions fulfill

\begin{align}
\int d^4u\,
E_{p}(u)
E_{p'}^{*}(u)
&=
\delta_{\ell,\ell\,'}
\delta(p_{\tau}-p_{\tau}')
\delta[\omega(\zeta-\zeta')]
\delta(p_{z}-p_{z}'),
\label{eq:RitusOrthogonal}
\\
\sumint dp\,
E_p(u)
E_p^{*}(u')
&=
\delta^{4}(u-u').
\label{eq:RitusCompleteness}
\end{align}
Together, Eqs.~(\ref{eq:RitusOrthogonal}) and (\ref{eq:RitusCompleteness}) establish the orthonormality and
completeness of the scalar Ritus basis, which will be used below
to construct the corresponding vector basis and diagonalize the
magnetic spin operator.

\section{Vector Ritus Basis and Diagonalization of the Magnetic Spin Operator}\label{secIII}

This section develops the vector Ritus representation required for the charged Proca operator in a constant magnetic background. We first determine the eigenvectors of the magnetic spin operator and then combine them with the scalar Ritus eigenfunctions to construct the complete vector basis. The covariant Lorenz constraint is treated separately, as a condition on the expansion coefficients that selects the physical Proca subspace.

\subsection{Magnetic Spin Operator and Polarization Basis}

The scalar basis diagonalizes the orbital Landau dynamics of the charged Proca operator. The remaining nontrivial structure originates from the magnetic coupling acting on the Lorentz indices of the vector field. This contribution is described by the magnetic spin operator

\begin{equation}
\Sigma_{\mu\nu}
=
2ieF_{\mu\nu},
\label{eq:SigmaOperator}
\end{equation}

which acts exclusively on the spin degrees of freedom.

For a constant and homogeneous magnetic field directed along the positive $z$ axis, we have $F_{12}=-F_{21}=B$. Therefore, the operator $\Sigma$ assumes the matrix representation

\begin{equation}
\Sigma_{\mu\nu}
=
2\,\omega\,
\begin{pmatrix}
0&0&0&0\\
0&0&i&0\\
0&-i&0&0\\
0&0&0&0
\end{pmatrix}.
\label{eq:SigmaMatrix}
\end{equation}

The corresponding eigenvalue problem is

\begin{equation}
\Sigma_{\mu\nu}
\epsilon_\nu^{(\lambda)}
=
\sigma_\lambda
\epsilon_\mu^{(\lambda)},
\label{eq:SigmaEigen}
\end{equation}

whose normalized eigenvectors are

\begin{equation}
\epsilon_\mu^{(T)}
=
\begin{pmatrix}
\,1\,\\
0\\
0\\
0
\end{pmatrix},
\qquad
\epsilon_\mu^{(-)}
=
\frac{1}{\sqrt2}
\begin{pmatrix}
\,0\,\\
1\\
i\\
0
\end{pmatrix},
\qquad
\epsilon_\mu^{(+)}
=
\frac{1}{\sqrt2}
\begin{pmatrix}
0\\
1\\
-i\\
0
\end{pmatrix},
\qquad
\epsilon_\mu^{(L)}
=
\begin{pmatrix}
\,0\,\\
0\\
0\\
1
\end{pmatrix},
\label{eq:PolarizationVectors}
\end{equation}

with eigenvalues $\sigma_{\lambda}$

\begin{equation}
\sigma_T=0,
\qquad
\sigma_-=-\,2\,\omega,
\qquad
\sigma_+=+\,2\,\omega,
\qquad
\sigma_L=0.
\label{eq:SigmaEigenvalues}
\end{equation}

The polarization vectors defined on Eq.~(\ref{eq:PolarizationVectors}) satisfy

\begin{equation}
\epsilon_\mu^{(\lambda)}\,
\epsilon_\mu^{(\lambda')\,*}
=
\delta_{\lambda\lambda'},
\qquad
\lambda,\lambda'
\in
\{T,+,-,L\},
\label{eq:PolarizationOrthogonality}
\end{equation}

together with the completeness relation

\begin{equation}
\sum_{\lambda}
\epsilon_\mu^{(\lambda)}\,
\epsilon_\nu^{(\lambda)\,*}
=
\delta_{\mu\nu}.
\label{eq:PolarizationCompleteness}
\end{equation}

\subsection{Vector Ritus Basis and Diagonalization of the Proca Operator}

Since the polarization vectors $\epsilon_\mu^{(\lambda)}$ form a complete basis, the generic vector structure $w_\mu$ introduced in the ansatz~\eqref{eq:Proca_generic_ansatz} can be expanded in terms of these vectors. Moreover, since the scalar Ritus eigenfunctions form a complete basis in coordinate space, the general solution can be written as
\begin{equation}
W_\mu(u)
=
\sum_{\lambda}
{\sumint} dp\,
c_\lambda(p)\,
E_p(u)\epsilon_\mu^{(\lambda)},
\label{eq:W_Ritus_expansion}
\end{equation}
where $c_\lambda(p)$ are the corresponding expansion coefficients,  $p\equiv(p_\tau,\ell,\zeta,p_z)$ collectively denotes the quantum numbers, and the notation
\begin{equation}
\sumint dp
\equiv
\sum_{\ell=0}^{\infty}
\int\, dp_\tau dp_z d(\omega\zeta)
\end{equation}
is introduced. This decomposition allows us to define the vector Ritus eigenfunction basis,
\begin{equation}
{E}^{(\lambda)}_{p,\mu}(u)
\equiv
E_p(u)\,
\epsilon_\mu^{(\lambda)},
\label{eq:VectorRitus}
\end{equation}
where $E_p$ is given by Eq.~(\ref{eq:RitusExplicit}).

The orthogonality and completeness relations of the vector Ritus basis,
\begin{equation}
\int d^{4}u\,
{E}^{(\lambda)}_{p,\mu}(u)\,
{E}^{(\lambda')*}_{p',\mu}(u)
=
\delta_{\lambda\lambda'}
\,
\delta_{\ell,\ell'}
\,
\delta(p_{\tau}-p_{\tau}')
\,
\delta[\omega(\zeta-\zeta')]
\,
\delta(p_{z}-p_{z}').
\label{eq:VectorRitusOrthogonality}
\end{equation}
and
\begin{equation}
\sum_{\lambda}\,\sumint dp\,
{E}^{(\lambda)}_{p,\mu}(u)\,
{E}^{(\lambda)\,*}_{p,\nu}(u')
=
\delta_{\mu\nu}
\delta^{4}(u-u').
\label{eq:VectorRitusCompleteness}
\end{equation}
follow immediately from Eqs.~(\ref{eq:RitusOrthogonal}) and (\ref{eq:PolarizationOrthogonality}), and Eqs.~(\ref{eq:RitusCompleteness}) and
(\ref{eq:PolarizationCompleteness}), respectively.

Since the scalar Ritus basis diagonalizes the Euclidean operator while the polarization vectors diagonalize the magnetic spin operator, the basis (\ref{eq:VectorRitus}) completely separates the orbital Landau dynamics from the vector structure induced by the external magnetic field. 

Consequently, the Proca operator in the vector Ritus basis becomes diagonal in the polarization basis, such that
\begin{eqnarray}
\mathcal{O}_{\mu\nu}\,E_{p,\nu}^{(\lambda)}(u) = -\,\left(p^{2}+m_{0}^2+\sigma_{\lambda}\right) E_{p,\mu}^{(\lambda)}(u),
\label{operatorE}
\end{eqnarray}

Finally, it is important to emphasize that the vector Ritus basis defined in Eq.~(\ref{eq:VectorRitus}) constitutes a complete orthonormal basis independently of the Proca constraint. The covariant Lorenz condition, Eq.~(\ref{eq:ProcaConstraintCorrect}), does not modify the basis itself; rather, it imposes linear relations among the expansion coefficients associated with neighboring Landau levels. Consequently, the orthogonality and completeness relations established above remain valid, whereas the physical Proca subspace is selected only after enforcing the covariant constraint. The detailed derivation of the Proca constraint is presented in Appendix~\ref{app:constraint_derivation}.

\section{Exact Green's Function}\label{secIV}\label{sec:green_function}

Having established the spectral representation of the Proca operator in Eq.~(\ref{operatorE}), the construction of the corresponding Green's function becomes immediate. We first construct the Green's function in the complete vector Ritus space before imposing the covariant Lorenz constraint. This  construction provides the spectral inverse of the operator $\mathcal O_{\mu\nu}$ in the complete four-dimensional vector space. The physical Proca propagator will subsequently be obtained by restricting this Green's function to the subspace selected by the Lorenz condition.

\subsection{Green's function of a charged vector field in the complete vector space}\label{subsec:completevecspa}

We define the Green's function in the complete vector space as the inverse of the operator $\mathcal{O}$,
\begin{equation}
\mathcal{O}_{\mu\alpha}
G^{\rm{full}}_{\alpha\nu}(u,u')
=
-\,\delta_{\mu\nu}\,
\delta^{(4)}(u-u'),
\label{GreenDefinition}
\end{equation}
where operator $\mathcal{O}$ is given by Eq.~(\ref{operator}).

Since the vector Ritus functions form a complete basis, the Green's function admits the expansion
\begin{equation}
G^{\rm{full}}_{\mu\nu}(u,u')
=
\sum_{\lambda}\,\sumint dp\,
E^{(\lambda)}_{p,\mu}(u)\,\mathcal G_\lambda(p)\,E^{(\lambda)\,*}_{p,\nu}(u')\,.
\label{eq:RitusAnsatzGreen}
\end{equation}

Substituting Eq.~(\ref{eq:RitusAnsatzGreen}) into Eq.~(\ref{GreenDefinition}) and using Eqs. (\ref{operatorE}) and (\ref{eq:VectorRitusCompleteness}), obtained in the previous section, one immediately obtains
\begin{equation}
\mathcal G_{\lambda}(p)
=
\frac{1}
{p^{2}+m_0^{2}+\sigma_{\lambda}},
\label{MomentumKernel}
\end{equation}
where $p^2$ is given by Eq.~(\ref{p2}).

Therefore, the Green's function defined in Eq.~(\ref{eq:RitusAnsatzGreen}), in the complete vector Ritus space, reads
\begin{equation}
G^{\rm{full}}_{\mu\nu}(u,u')
=
\sum_{\lambda}
\epsilon^{(\lambda)}_{\mu}
\epsilon^{(\lambda)\,*}_{\nu}
\sumint dp\,
\frac{
E_p(u)
E_p^{*}(u')
}
{p^{2}+m_0^{2}+\sigma_{\lambda}}.
\label{SpectralGreen}
\end{equation}

Equation~\eqref{SpectralGreen} is the exact inverse of the Proca operator in the full vector space. The orbital dynamics is encoded in the scalar Ritus eigenfunctions, while the spin dependence resides in the polarization vectors $\epsilon_\mu^{(\lambda)}$ and the corresponding eigenvalues $\sigma_\lambda$. At this stage, the sum over $\lambda$ runs over the complete polarization basis $\lambda\in\{T,+,-,L\}$, and the physical constraint has not yet been imposed explicitly. Before imposing this constraint in Sec.~\ref{subsec:PhysicalProcaSubspace}, it is convenient to recast the Green's function in a proper-time representation.

\subsection{Green's function of the Charged Proca Field in Schwinger representation}

We now rewrite Eq.~(\ref{SpectralGreen}) in Schwinger's proper-time form $S$, through the identity
\begin{equation}
\frac{1}{A}
=
\int_0^\infty dS\,\exp{(-SA)},
\label{eq:ProperTimeIdentitySec4}
\end{equation}
for $A = p^2+m_{0}^2 + \sigma_\lambda$.

After a laborious algebra in the scalar sector (see Refs.~\cite{Lawrie,RBEF2024} for technical details), we finally obtain the exact Green's function of the charged Proca field in proper-time form
\begin{align}
G_{\mu\nu}^{\rm{full}}(u,u')
&=
\exp\!\Big[ie\Phi(u,u')\Big]
\sum_{\lambda}
\epsilon^{(\lambda)}_{\mu}
\epsilon^{(\lambda)\,*}_{\nu}
\int_0^\infty dS\,
\frac{e^{-S(m_{0}^2+\sigma_\lambda)}}{\cosh(\omega S)}
\nonumber\\[1mm]
&\qquad\times
\int \frac{d^4p}{(2\pi)^4}\,
e^{ip_\mu (u-u')_\mu}
\exp\!\left\{
-S\left[
p_\tau^2+p_z^2
+\frac{\tanh(\omega S)}{\omega S}(p_x^2+p_y^2)
\right]
\right\}.
\label{eq:VectorGreenFinal}
\end{align}
Eq.~\eqref{eq:VectorGreenFinal} provides the exact proper-time representation of the Euclidean Green's function of the charged Proca field in a constant magnetic background and is one of the novel results presented in this paper, providing a new Euclidean representation of the charged spin-one propagator. It follows from the extension to the spin-one case of the methodology developed in Refs.~\cite{RBEF2024, Correa}.
The orbital dynamics is entirely determined by the scalar magnetic kernel, whereas the spin-one structure is encoded through the polarization projectors and the corresponding magnetic eigenvalues. Also, it constitutes the proper-time representation of the Green function in the complete vector Ritus space.

The Green's function in Eq.~\eqref{eq:VectorGreenFinal} contains the Schwinger phase associated with the external magnetic field. Factoring out this phase, we may write
\begin{equation}
G_{\mu\nu}^{\rm{full}}(u,u')
=
e^{ie\Phi(u,u')}
\widetilde G_{\mu\nu}^{\rm{full}}(u-u'),
\label{eq:SchwingerFactorization}
\end{equation}
where $\widetilde G_{\mu\nu}^{\rm{full}}$ denotes the translationally invariant part of the propagator. In the Landau gauge, the Schwinger phase is given by
\begin{equation}
\Phi(u,u')
=
\frac{B}{2}(x+x')(y-y').
\label{eq:PhiExplicitSec5}
\end{equation}
The momentum-space proper-time representation corresponds to the Fourier transform of this translationally invariant kernel, without requiring an additional gauge transformation.

This factorization separates the Schwinger phase from the orbital and spin dynamics encoded in the proper-time kernel and polarization structure. The resulting translationally invariant kernel provides a convenient starting point for studying finite-temperature and finite-size effects, as discussed in Sec.~\ref{secVI}.

Having obtained the proper-time representation in the complete vector Ritus space and identified its translationally invariant part, we now turn to the physical Proca propagator. In the following subsection, we impose the covariant Lorenz constraint to identify the physical polarization states and construct the corresponding Green's function.

\subsection{Physical Proca Subspace and the Lorenz Constraint}\label{subsec:PhysicalProcaSubspace}

The Green's function obtained in the previous subsection is defined in the complete four-dimensional vector Ritus space. The physical Proca field, however, must satisfy the covariant Lorenz condition
\begin{equation}
D_\mu W_\mu=0.
\label{eq:PhysicalLorenz}
\end{equation}
As shown in Appendix~\ref{app:constraint_derivation}, this condition becomes
\begin{equation}
i p_\tau c_T^{(\ell)}
+\sqrt{\omega(\ell+1)}\,c_-^{(\ell+1)}
-\sqrt{\omega\ell}\,c_+^{(\ell-1)}
+i p_z c_L^{(\ell)}
=0.
\label{eq:PhysicalConstraint}
\end{equation}

The orbital-index shifts arise from the ladder action of the transverse covariant derivatives on the scalar Ritus functions. Consequently, the physical subspace cannot be obtained by simply removing one of the static polarization vectors.

It is useful to distinguish the orbital Landau-level index $\ell$, which labels the scalar Ritus eigenfunctions, from the physical Landau-level index $l$. Equation~\eqref{eq:PhysicalConstraint} shows that the modes
\begin{equation*}
c_T^{(\ell)},\qquad
c_-^{(\ell+1)},\qquad
c_+^{(\ell-1)},\qquad
c_L^{(\ell)}
\end{equation*}
belong to the same physical spectral level, since the orbital shifts are compensated by the spin--magnetic eigenvalues (see Appendix~\ref{App:PhysicalSubspace}). We therefore define
\begin{equation}
l=\ell+1.
\label{eq:PhysicalLandauIndex}
\end{equation}
Thus, for $l\geq1$, the amplitudes belonging to the same physical multiplet are
\begin{equation}
c_T^{(l-1)},\qquad
c_-^{(l)},\qquad
c_+^{(l-2)},\qquad
c_L^{(l-1)}.
\label{eq:PhysicalMultiplet}
\end{equation}
For $l=1$, the $c_+^{(l-2)}$ component is absent, while the exceptional level $l=0$ is treated separately below.

After absorbing the phases and relative signs of the covariant derivatives into the polarization basis, the Lorenz constraint defines the effective Euclidean momentum

\begin{equation}
\bar{p}_\mu
=
\left(
p_\tau,\,
\sqrt{\omega l},\,
\sqrt{\omega(l-1)},\,
p_z
\right),
\qquad l\geq1,
\label{eq:PhysicalMomentum}
\end{equation}
whose temporal and longitudinal components originate from the action of $D_\tau$ and $D_z$, while the transverse components arise from the
ladder action of $D_x$ and $D_y$. Its squared norm is
\begin{equation}
\bar{p}^2
=
p_\tau^2+p_z^2+\omega(2l-1).
\label{eq:PhysicalMomentumNorm}
\end{equation}
Accordingly, the common spectral denominator is
\begin{equation}
\Delta_l
=
p_\tau^2+p_z^2+m_{0}^2+\omega(2l-1),
\label{eq:PhysicalDenominator}
\end{equation}
which, for $l\geq1$, can equivalently be written as
\begin{equation}
\Delta_l=\bar{p}^2+m_{0}^2.
\label{eq:PhysicalDenominatorMomentum}
\end{equation}

Let $\varepsilon^{(r,l)}$ denote the independent physical polarization vectors obtained after imposing the Lorenz constraint. For the generic
levels, they satisfy
\begin{equation}
\bar{p}\cdot\varepsilon^{(r,l)}=0,
\qquad r=1,2,3.
\label{eq:PhysicalTransversality}
\end{equation}
For a generic level containing the three physical spin-one states, the on-shell polarization sum takes the Euclidean Proca form
\begin{align}
\sum_{r=1}^{3}
\varepsilon_\mu^{(r,l)}
\varepsilon_\nu^{(r,l)*}
&\equiv P_{\mu\nu}^{T}(\bar p)\nonumber\\
&=\delta_{\mu\nu}
+\frac{\bar{p}_\mu\bar{p}_\nu}{m_{0}^2},
\qquad
\bar{p}^2=-m_{0}^2,
\label{eq:PhysicalPolarizationSum}
\end{align}
where $l\geq2$ is understood. For real Euclidean momenta, the transverse projector is instead
\begin{equation}
P_{\mu\nu}^{T}(\bar p)
=
\delta_{\mu\nu}
-\frac{\bar p_\mu\bar p_\nu}{\bar p^2},
\qquad \bar p^2\neq 0,
\label{eq:OffShellTransverseProjector}
\end{equation}
where the polarization coefficients are expressed in the effective-momentum convention of Eq.~\eqref{eq:PhysicalMomentum}.

The transverse projector alone does not invert the complete off-shell Proca operator. To identify the complementary contribution, we return to the Green-function equation,
\begin{equation}
\left[
(D^2-m_{0}^2)\delta_{\mu\alpha}
-D_\mu D_\alpha
-\Sigma_{\mu\alpha}
\right]
G_{\alpha\nu}^{\rm phys}
=
-\,\delta_{\mu\nu}\delta^{(4)}(u-u').
\label{eq:PhysicalGreenEquation}
\end{equation}

We consider the complete vector Ritus expansion without imposing the Lorenz constraint on the Green-function coefficients. The term $D_\mu D_\alpha$ couples neighboring orbital Landau levels, so that an expansion diagonal in the orbital index alone is insufficient. Instead, the shifted multiplets of Eq.~\eqref{eq:PhysicalMultiplet} form blocks closed under the full Proca operator.

Within each block, the orbital and magnetic-spin terms are diagonalized by the vector Ritus construction, yielding 
$-(\bar p^2+m_0^2)\delta_{\mu\alpha}$. The ladder identities further give
\begin{equation}
D_\mu D_\alpha W_\alpha
\;\longleftrightarrow\;
-\bar p_\mu\bar p_\alpha C_\alpha^{(l)}.
\label{eq:RitusDivergenceMapping}
\end{equation}
Here, $C_\alpha^{(l)}$ denotes the coefficient vector in the effective-momentum convention of Eq.~\eqref{eq:PhysicalMomentum}.
Consequently, the Green-function equation reduces to
\begin{equation}
\left[
\left(\bar{p}^2+m_{0}^2\right)\delta_{\mu\alpha}
-\bar{p}_\mu\bar{p}_\alpha
\right]
G_{\alpha\nu}^{\rm phys}\!\left(\bar{p}\right)
=
\delta_{\mu\nu}.
\label{eq:ReducedGreenDefinition}
\end{equation}
Introducing the longitudinal projector as the complement of Eq.~\eqref{eq:OffShellTransverseProjector},
\begin{equation}\label{eq:OffShellLongProjector}
P_{\mu\nu}^{L}(\bar p)
=
\frac{\bar p_\mu\bar p_\nu}{\bar p^2},
\end{equation}
the inversion of Eq.~\eqref{eq:ReducedGreenDefinition}
gives
\begin{equation}
G_{\mu\nu}^{\rm phys}(\bar p)
=
\frac{P_{\mu\nu}^{T}}{\Delta_l}
+\frac{P_{\mu\nu}^{L}}{m_0^2}\,,
\label{eq:PhysicalPropagatorProjectors}
\end{equation}
or equivalently,
\begin{equation}
G_{\mu\nu}^{\rm phys}\!\left(\bar{p}\right)
=
\frac{1}{\Delta_l}
\left(
\delta_{\mu\nu}
+\frac{\bar{p}_\mu\bar{p}_\nu}{m_{0}^2}
\right),
\label{eq:PhysicalPropagatorReduced}
\end{equation}
where for $l=1$, the identity and effective momentum  are understood as restricted to the three available components of the multiplet, whereas for $l\geq 2$ they act on the full four-component multiplet. This is the complete off-shell Euclidean Proca propagator. The longitudinal contribution is nonpropagating but necessary for inverting the full operator.

The level $l=0$ is exceptional: the physical multiplet reduces to
the single mode $c_-^{(0)}$, for which the Lorenz constraint is
identically satisfied. Accordingly, its propagator is obtained
by projecting onto the surviving polarization,
\begin{equation}
G_{\mu\nu}^{(0)}(p)
=
\frac{\Pi_{\mu\nu}^{(-)}}{\Delta_0}.
\end{equation}
Here, $\Delta_0=p_\tau^2+p_z^2+m_0^2-\omega$, and
\begin{equation}
\Pi_{\mu\nu}^{(-)}
\equiv
\epsilon_\mu^{(-)}
\epsilon_\nu^{(-)*}
\end{equation}
is the projector onto the surviving circular polarization.
The physical interpretation and state counting of these levels
are discussed in Appendix~\ref{App:PhysicalSubspace}.

To construct the coordinate-space representation, we introduce
the normalized gradient Ritus mode
\begin{equation}
\mathcal E_\mu^{(g,l)}(u)
=
\frac{D_\mu E_p^{(l-1)}(u)}
{\sqrt{\bar p^2}},
\qquad l\geq1,
\label{eq:PhysicalGradientMode}
\end{equation}
which belongs to the shifted multiplet of
Eq.~\eqref{eq:PhysicalMultiplet} and is orthogonal to its
transverse modes.

We denote the corresponding transverse vector Ritus modes
by $\mathcal E_\mu^{(r,l)}(u)$, constructed from neighboring
orbital Ritus functions as detailed in
Appendix~\ref{PhysicalSubspace}. The complete off-shell
Green function then takes the spectral form
\begin{equation}
\begin{aligned}
G_{\mu\nu}^{\rm phys}(u,u')
={}&
\sumint d\bar p\,
\frac{1}{\Delta_l}
\sum_{r=1}^{\mathcal P_l}
\mathcal E_\mu^{(r,l)}(u)
\mathcal E_\nu^{(r,l)*}(u')
\\
&+
\sum_{l=1}^{\infty}
\int dp_\tau\,dp_z\,d(\omega\zeta)\,
\frac{
\mathcal E_\mu^{(g,l)}(u)
\mathcal E_\nu^{(g,l)*}(u')
}{m_0^2}.
\end{aligned}
\label{eq:PhysicalSpectralGreen}
\end{equation}
where
\begin{equation}
\sumint d\bar{p}
\equiv
\sum_{l=0}^{\infty}
\int dp_\tau\,dp_z\,d(\omega\zeta),
\end{equation}
and $\mathcal P_l$ denotes the number of transverse
polarizations available at level $l$:
\begin{equation}
\mathcal P_l
=
\begin{cases}
1, & l=0,\\[2mm]
2, & l=1,\\[2mm]
3, & l\geq2.
\end{cases}
\label{eq:PhysicalStateCounting}
\end{equation}
The gradient contribution starts at $l=1$, since the
exceptional $l=0$ sector has no gradient partner.

Unlike the complete vector Ritus basis of
Eq.~\eqref{SpectralGreen}, the transverse modes
$\mathcal E_\mu^{(r,l)}$ involve correlated spin and
orbital Landau-level components. Consequently, the
polarization sum in Eq.~\eqref{eq:PhysicalSpectralGreen}
cannot generally be factorized from the Landau-level
sum, as discussed in Appendix~\ref{PhysicalSubspace}.

\subsection{Physical Proca propagator in the proper-time representation}\label{landausumpropa}

We now obtain the proper-time representation of the complete off-shell Proca Green function. Starting from the spectral representation~\eqref{eq:PhysicalSpectralGreen}, the Landau-level sum can be performed following the procedure developed in Ref.~\cite{Sanchez}. There, the propagator is first written in proper time, the parabolic-cylinder functions entering the Ritus eigenfunctions are expressed through their integral representation, and the resulting Landau-level series is evaluated using the corresponding generating-function identity. The remaining integrations over the continuous Ritus quantum numbers are then Gaussian. In the present notation, the same Landau level sum can be implemented, obtaining
\begin{equation}
G_{\mu\nu}^{\mathrm{phys}}(u,u')
=e^{ie\Phi(u,u')}
\int\frac{d^4p}{(2\pi)^4}\,
e^{ip\cdot(u-u')}
G_{\mu\nu}^{\mathrm{phys}}(p),
\label{eq:physical_fourier_crosscheck}
\end{equation}
where
\begin{align}
G_{\mu\nu}^{\mathrm{phys}}(p)
={}&
\int_0^\infty dS\,
\frac{
\exp\left[
-S(m_{0}^2+p_\parallel^2)
-\dfrac{\tanh(\omega S)}{\omega}p_\perp^2
\right]
}{
\cosh(\omega S)
}
\nonumber\\
&\times
\left[
M_{\mu\nu}(S)
+
\frac{1}{m_{0}^2}
\left(
\mathcal P_\mu(S)
\overline{\mathcal P}_\nu(S)
+
N_{\mu\nu}(S)
\right)
\right],
\label{eq:physical_proper_time_crosscheck}
\end{align}
with $\omega=eB$. The tensor structures entering this expression are
\begin{equation}
M_{\mu\nu}(S)
=
\delta_{\mu\nu}^{\parallel}
+
\delta_{\mu\nu}^{\perp}\cosh(2\omega S)
-i\frac{eF_{\mu\nu}}{\omega}\sinh(2\omega S),
\label{eq:M_crosscheck}
\end{equation}
\begin{equation}
\mathcal P_\mu(S)
=
p_\mu
-i\frac{eF_{\mu\alpha}}{\omega}
p_\alpha\tanh(\omega S),
\qquad
\overline{\mathcal P}_\nu(S)
=
p_\nu
-i p_\beta
\frac{eF_{\beta\nu}}{\omega}
\tanh(\omega S),
\label{eq:P_crosscheck}
\end{equation}
and
\begin{equation}
N_{\mu\nu}(S)
=
\frac{1}{2}
\left[
ieF_{\mu\nu}
-\omega\tanh(\omega S)\,
\delta_{\mu\nu}^{\perp}
\right].
\label{eq:N_crosscheck}
\end{equation}

It is useful to observe that the tensor structure of Eq.~\eqref{eq:physical_proper_time_crosscheck} follows directly from the relation between the physical and complete-space Green functions,
\begin{equation}
G_{\mu\nu}^{\mathrm{phys}}(u,u')
=
\left(
\delta_{\mu\alpha}
-\frac{D_\mu D_\alpha}{m_{0}^2}
\right)
G_{\alpha\nu}^{\mathrm{full}}(u,u').
\label{eq:physical_full_crosscheck}
\end{equation}
This relation provides an alternative construction of the complete off-shell Proca propagator from the Green function obtained in Sec.~\ref{subsec:completevecspa}. The identity term generates $M_{\mu\nu}(S)$, whereas the covariant-derivative contribution produces $\mathcal P_\mu(S)\overline{\mathcal P}_\nu(S)+N_{\mu\nu}(S)$. A closely related structure appears in the Minkowski-space construction of Ref.~\cite{Sanchez}, Eq.~(53), where the differential operators act separately on the two Ritus eigenfunctions before the Landau-level summation.

The resulting proper-time representation, Eq.~\eqref{eq:physical_proper_time_crosscheck}, can be compared directly with the Minkowski-space result of Ref.~\cite{Sanchez}. Using $\omega=eB$ and $\phi^{\mu\nu}=F^{\mu\nu}/B$, and performing the inverse Wick rotation together with the corresponding continuation of the Lorentz indices, the Euclidean tensor structures $M_{\mu\nu}$, $\mathcal P_\mu\overline{\mathcal P}_\nu$, and $N_{\mu\nu}$ reproduce term by term the Minkowski unitary-gauge propagator, Eq.~(61) of Ref.~\cite{Sanchez}. In particular, this independent Euclidean construction confirms the discrepancy with the conventional expression for the $W$ boson propagator in an external magnetic field~\cite{Mikheev_Book}, previously identified in Ref.~\cite{Sanchez}.

The construction presented in this section provides the complete off-shell Proca propagator in a constant magnetic background, including the exceptional Landau levels. The explicit Ritus decomposition also provides a natural starting point for extending the analysis to a general $R_\xi$ gauge. In the following section, we use this framework to separate the transverse and scalar-gradient sectors and construct the corresponding gauge-fixed propagator.

\section{Extension to $R_\xi$ gauge}
\label{secV}

The vector Ritus construction developed above can also be extended to a general $R_\xi$ gauge. This extension assumes a gauge-theory completion of the massive vector sector, with the vector--Goldstone mixing removed by gauge fixing. Here, $\xi$ denotes the gauge-fixing parameter, whereas $\zeta$ denotes the continuous Ritus quantum number introduced in Sec.~\ref{secII}.

\subsection{Gauge-fixed vector operator and invariant subspaces}

In the Euclidean conventions of Eq.~\eqref{operator}, the gauge-fixed vector operator is
\begin{equation}
\mathcal K_{\mu\nu}^{(\xi)}
=
(-D^2+m_0^2)\delta_{\mu\nu}
+\Sigma_{\mu\nu}
+\left(1-\frac{1}{\xi}\right)D_\mu D_\nu,
\label{eq:RxiOperator}
\end{equation}
where $\Sigma_{\mu\nu}=2ieF_{\mu\nu}$, as defined previously. The corresponding Green's function satisfies
\begin{equation}
\mathcal K_{\mu\alpha}^{(\xi)}
G_{\alpha\nu}^{(\xi)}(u,u')
=
\delta_{\mu\nu}\delta^{(4)}(u-u').
\label{eq:RxiGreenEquation}
\end{equation}

For the constant magnetic background, the commutator $[D^2,D_\mu]=2ieF_{\mu\nu}D_\nu$ implies
\begin{equation}
\mathcal K_{\mu\nu}^{(\xi)}D_\nu
=
\frac{1}{\xi}
D_\mu(-D^2+\xi m_0^2).
\label{eq:RxiGradientIdentity}
\end{equation}
This identity shows that the covariant gradients of the scalar Ritus eigenfunctions form an invariant subspace of the gauge-fixed operator. Indeed, using $-D^2E_p^{(\ell)}=p^2E_p^{(\ell)}$, we obtain
\begin{equation}
\mathcal K_{\mu\nu}^{(\xi)}
D_\nu E_p^{(\ell)}
=
\frac{p^2+\xi m_0^2}{\xi}
D_\mu E_p^{(\ell)}.
\label{eq:RxiGradientEigenvalue}
\end{equation}
Therefore, the scalar-gradient modes are eigenfunctions of the vector operator with a gauge-dependent eigenvalue, whereas the transverse modes retain the physical Proca spectrum.

\subsection{Spectral propagator and the unitary-gauge limit}

To identify the gauge-dependent sector, we return to the scalar-gradient modes introduced in Eq.~\eqref{eq:PhysicalGradientMode}. In the original complex polarization basis, the gradient of a scalar Ritus eigenfunction with $\ell=l-1$ is represented by
\begin{equation}
g^{(l)}
=
\begin{pmatrix}
ip_\tau\\
-\sqrt{\omega l}\\
\sqrt{\omega(l-1)}\\
ip_z
\end{pmatrix},
\qquad
g^{(l)\dagger}g^{(l)}=\bar p^2,
\label{eq:RxiGradientVector}
\end{equation}
where $\bar p^2$ is defined in Eq.~\eqref{eq:PhysicalMomentumNorm}. For $l=1$, the multiplet contains only the $T$, $-$, and $L$ polarization components.

The Lorenz constraint of Eq.~\eqref{eq:PhysicalConstraint} is equivalent to $g^{(l)\dagger}c^{(l)}=0$. The scalar-gradient direction is thus orthogonal to the divergence-free polarization subspace.

To express the gauge-fixed operator in the same effective-momentum convention as Sec.~\ref{subsec:PhysicalProcaSubspace}, we use the unitary phase transformation
\begin{equation}
U=\operatorname{diag}(-i,-1,1,-i),
\qquad
Ug^{(l)}=\bar p,
\label{eq:RxiGradientMomentum}
\end{equation}
restricted to the available components for $l=1$. The scalar-gradient and transverse subspaces are then described by the longitudinal and transverse projectors $P_{\mu\nu}^{L}$ and $P_{\mu\nu}^{T}$ already defined in Eqs.~\eqref{eq:OffShellLongProjector} and~\eqref{eq:OffShellTransverseProjector}.

In this convention, the reduced gauge-fixed operator takes the spectral form
\begin{equation}
\mathcal K_{\mu\nu}^{(\xi,l)}(\bar p)
=
(\bar p^2+m_0^2)P_{\mu\nu}^{T}
+
\frac{\bar p^2+\xi m_0^2}{\xi}
P_{\mu\nu}^{L}.
\label{eq:RxiSpectralOperator}
\end{equation}
The transverse sector retains the eigenvalue $\bar p^2+m_0^2$, whereas the scalar-gradient sector carries the gauge-dependent eigenvalue
$(\bar p^2+\xi m_0^2)/\xi$. Since the two projectors are mutually orthogonal, the corresponding Green's function follows by inverting their respective eigenvalues:
\begin{equation}
G_{\mu\nu}^{(\xi,l)}(\bar p)
=
\frac{P_{\mu\nu}^{T}}{\bar p^2+m_0^2}
+
\frac{\xi P_{\mu\nu}^{L}}{\bar p^2+\xi m_0^2},
\qquad l\geq1.
\label{eq:RxiSpectralPropagator}
\end{equation}

For $l=1$, the multiplet contains two transverse modes and one scalar-gradient mode, whereas for
$l\geq2$ it contains three transverse modes and one gradient mode. The exceptional $l=0$ level
contains only the $(-)$ polarization, for which the Lorenz constraint is identically satisfied.
Its propagator is therefore independent of $\xi$
\begin{equation}
G_{\mu\nu}^{(\xi,0)}(p)
=
\frac{\Pi_{\mu\nu}^{(-)}}
{p_\tau^2+p_z^2+m_0^2-\omega}.
\label{eq:RxiLowestLevel}
\end{equation}

Using the projector definitions of Sec.~4, the propagator for $l\geq1$ can also be written as
\begin{equation}
G_{\mu\nu}^{(\xi,l)}(\bar p)
=
\frac{\delta_{\mu\nu}}{\bar p^2+m_0^2}
+
\frac{(\xi-1)\bar p_\mu\bar p_\nu}
{(\bar p^2+m_0^2)(\bar p^2+\xi m_0^2)}\,.
\label{eq:RxiExpandedPropagator}
\end{equation}
Following the Landau-level resummation of Sec.~\ref{landausumpropa}, the corresponding
proper-time representation is obtained from Eq.~\eqref{eq:physical_proper_time_crosscheck} by replacing
the factor $1/m_0^2$ multiplying the tensor combination
$\mathcal P_\mu\overline{\mathcal P}_\nu+N_{\mu\nu}$ with
\begin{align}
\frac{1-e^{-S(\xi-1)m_0^2}}{m_0^2}\,,    
\end{align}
while leaving the magnetic tensor structures unchanged.

For $\xi=1$, Eq.~\eqref{eq:RxiExpandedPropagator} reduces to the Feynman-gauge propagator. In the limit $\xi\to\infty$, it becomes
\begin{equation}
\lim_{\xi\to\infty}
G_{\mu\nu}^{(\xi,l)}(\bar p)
=
\frac{1}{\bar p^2+m_0^2}
\left(
\delta_{\mu\nu}
+\frac{\bar p_\mu\bar p_\nu}{m_0^2}
\right),
\qquad l\geq1.
\label{eq:RxiUnitaryLimit}
\end{equation}
which reproduces the complete off-shell Proca propagator in Eq.~\eqref{eq:PhysicalPropagatorReduced}, including its nonpropagating longitudinal contribution. The gauge-dependent scalar pole is removed in this limit, while the transverse spectral poles remain
unchanged.

Finally, the gauge-fixed Green's function can be expressed directly in terms of the complete-space propagator introduced in Sec.~\ref{subsec:completevecspa}. Using Eq.~\eqref{eq:RxiGradientIdentity} and following the derivation in Appendix~\ref{app:RxiOperatorProof}, we obtain
\begin{equation}
\begin{aligned}
G_{\mu\nu}^{(\xi)}(u,u')
={}&G_{\mu\nu}^{\mathrm{full}}(u,u')\\
&-(\xi-1)D_\mu
(-D^2+\xi m_0^2)^{-1}
D_\alpha G_{\alpha\nu}^{\mathrm{full}}(u,u').
\end{aligned}
\label{eq:RxiFullRelation}
\end{equation}
All covariant derivatives act on the first endpoint. The inverse scalar operator is understood as acting on the divergence of the complete-space Green's function. Equation~\eqref{eq:RxiFullRelation} extends the operator construction of Eq.~\eqref{eq:physical_full_crosscheck} to arbitrary $R_\xi$ gauge and reproduces the spectral result of Eq.~\eqref{eq:RxiExpandedPropagator}. For $\xi=1$, it reduces to the complete-space propagator, while the limit $\xi\to\infty$ recovers the physical Proca propagator. 

The resulting decomposition provides a natural starting point for investigating the role of different polarization sectors in a magnetic background. In a gauge-theory completion, the evaluation of gauge-independent observables requires including the corresponding Goldstone
and ghost contributions in addition to the vector propagator.

\section{Topological Winding Sectors and Mass Correction in a Magnetized Confined Proca Gas}\label{secVI}

In this section, we apply the translationally invariant proper-time
Green's function to investigate thermal, magnetic, and finite-size
effects on the mass parameter of a charged Proca gas ($W^\pm$ bosons).

We consider a charged Proca gas in the grand-canonical ensemble at
vanishing chemical potential, $\mu=0$. The system is in thermal
equilibrium at temperature $T=1/\beta$, with bosonic fields satisfying
periodic boundary conditions along the Euclidean-time direction.
The gas is confined along the compactified longitudinal $z$-direction
of length $L_z$, while the transverse $(x,y)$ plane remains
noncompact under a constant external magnetic field
$\mathbf B=B\hat{\mathbf z}$.

To implement the compactification along the Euclidean-time and
longitudinal directions, we first recall that the charged propagator
factorizes into a Schwinger phase and a translationally invariant
kernel,
\begin{equation}
G_{\mu\nu}^{\mathrm{phys}}(u,u')
=
e^{ie\Phi(u,u')}
\widetilde G_{\mu\nu}^{\mathrm{phys}}(u-u').
\end{equation}
For the purely magnetic background considered here, the gauge
potential has no components along the compactified $\tau$ and $z$
directions, so the corresponding electromagnetic holonomies are
trivial. Consequently, the boundary conditions can be imposed
directly on the translationally invariant kernel, consistently
with the discussion in Ref.~\cite{DittrichGies2000}.

Also, at the end of the section, we adopt an effective
mean-field description in which the topology-dependent propagator
correction enters the quadratic coefficient of a Ginzburg--Landau
free-energy density. This prescription is inspired by analogous
treatments in scalar field theories and is used here as an effective
model for the charged Proca field.

\subsection{Generalized Matsubara Formalism in $\tau$ and $z$}
\label{sec:matsubara_formalism}

Along the imaginary-time coordinate, the system satisfies the
Kubo-Martin-Schwinger (KMS) condition. Since $W^{\pm}$ is a bosonic
field, the thermal boundary condition is periodic along the
Euclidean-time circle~\cite{Khanna2014}.
Accordingly, the translationally invariant kernel satisfies
\begin{equation}
\widetilde G_{\mu\nu}^{\mathrm{phys}}
(\tau+\beta,z,r_{\perp})
=
\exp(i\pi\alpha_{\tau})\,
\widetilde G_{\mu\nu}^{\mathrm{phys}}
(\tau,z,r_{\perp}).
\end{equation}
where $\tau=u_0-u'_0$, $z=u_3-u'_3$, and $\mathbf r_\perp=\mathbf u_\perp-\mathbf u'_\perp$ denote the relative Euclidean-time, longitudinal, and transverse coordinates, respectively.
For bosonic periodic boundary conditions, we impose
$\alpha_{\tau}=0$.
The corresponding momentum components are discretized according
to $p_{\tau}\to\omega_{n_{\tau}}$, where
\begin{align}
\omega_{n_{\tau}}
=
\frac{\pi}{\beta}(2\,n_{\tau}),
\qquad n_{\tau}\in\mathbb{Z}.
\label{omegantau}
\end{align}
Here, $\omega_{n_\tau}$ denotes the bosonic Matsubara frequencies,
consistent with the periodic boundary conditions imposed along
the compactified Euclidean-time direction.

In contrast, no thermodynamic periodicity condition is imposed on the spatial coordinates~\cite{EPJC2026_Correa,JHEP2015_Agadjanov}. Therefore, for the compactified longitudinal direction, under the translation $z\to z+L_z$, we allow generalized boundary conditions characterized by periodic boundary conditions (PBC), anti-periodic boundary conditions (ABC), and quasi-periodic (twisted) boundary conditions (QBC):
\begin{equation}
\widetilde G_{\mu\nu}^{\text{phys}}(\tau,z+L_z,r_{\perp}) = \exp(i\pi\alpha_z) \,\widetilde G_{\mu\nu}^{\text{phys}}(\tau,z,r_{\perp}).
\end{equation}
The longitudinal momentum is quantized according to $p_{z}\to\omega_{n_{z}}$, with
\begin{align}
\omega_{n_{z}}=\frac{\pi}{L_{z}}(2\,n_{z}+\alpha_z), \qquad \qquad n_{z}\in\mathbb{Z},
\label{omeganz}
\end{align}
such that $\alpha_{z}=0$ (PBC), $\alpha_{z}=1$ (ABC), and $0<\alpha_{z}<1$ (QBC).

The continuous temporal and longitudinal integrations are consequently replaced by discrete Matsubara sums:
\begin{equation}
\int\frac{dp_{\tau}}{2\pi}\int\frac{dp_{z}}{2\pi} \longrightarrow \frac{1}{\beta L_{z}}\sum_{n_{\tau}=-\infty}^{+\infty}\sum_{n_{z}=-\infty}^{+\infty}.
\end{equation}

The physical Proca propagator in the compactified $(\tau, z)$ topology can then be written as
\begin{align}
\widetilde G_{\mu\nu}^{\text{phys}}(u-u') &= \frac{1}{\beta L_{z}}\sum_{n_{\tau}=-\infty}^{+\infty}\sum_{n_{z}=-\infty}^{+\infty}\int\frac{d^{2}p_{\perp}}{(2\pi)^{2}} \exp\left\{i\left[p_{||}\cdot r_{||}+p_{\perp}\cdot r_{\perp}\right]\right\} \nonumber \\
& \times \widetilde G_{\mu\nu}^{\text{phys}}(p_{||},p_{\perp}),
\end{align}
where $r_{||}=(\tau,z)$ and
\begin{align}
\widetilde G_{\mu\nu}^{\text{phys}}(p_{||},p_{\perp}) &= \int_{0}^{\infty}dS \, \frac{\exp\left\{-S\left[m_{0}^{2}+p_{||}^{2}+\frac{\tanh(\omega S)}{\omega S}p_{\perp}^{2}\right]\right\}}{\cosh(\omega S)} \nonumber \\
& \times \left\{M_{\mu\nu}(S)+\frac{1}{m_{0}^{2}}\left[\mathcal{P}_{\mu}(S)\overline{\mathcal{P}}_{\nu}(S)+N_{\mu\nu}(S)\right]\right\},
\end{align}
with 
\begin{align}
{\bf{p}}_{||}=(\omega_{n_{\tau}},\omega_{n_{z}}), \qquad {\bf{p}}_{\perp}=(p_{x},p_{y}),
\label{p}
\end{align}
being $\omega_{n_{\tau}}$ and $\omega_{n_{z}}$ given by Eq.~(\ref{omegantau}) and Eq.~(\ref{omeganz}), respectively.

The compactified $(\tau, z)$ sector has the toroidal topology $\mathbb{S}_{\tau}^{1}\times\mathbb{S}_{z}^{1}$, while the transverse directions remain noncompact. Therefore, the system is defined on the topology $\mathbb{S}_{\tau}^{1}\times\mathbb{S}_{z}^{1}\times\mathbb{R}^{2}$. Geometrically, we have a gas in a thermal bath with spatial longitudinal confinement, pervaded by a magnetic field. In this framework, quantum fluctuations propagate not only through flat transverse space $\mathbb{R}^{2}$ under the influence of the magnetic field $B$, but also wind around the compact thermal circle $\mathbb{S}_{\tau}^{1}$ and the spatial circle $\mathbb{S}_{z}^{1}$.

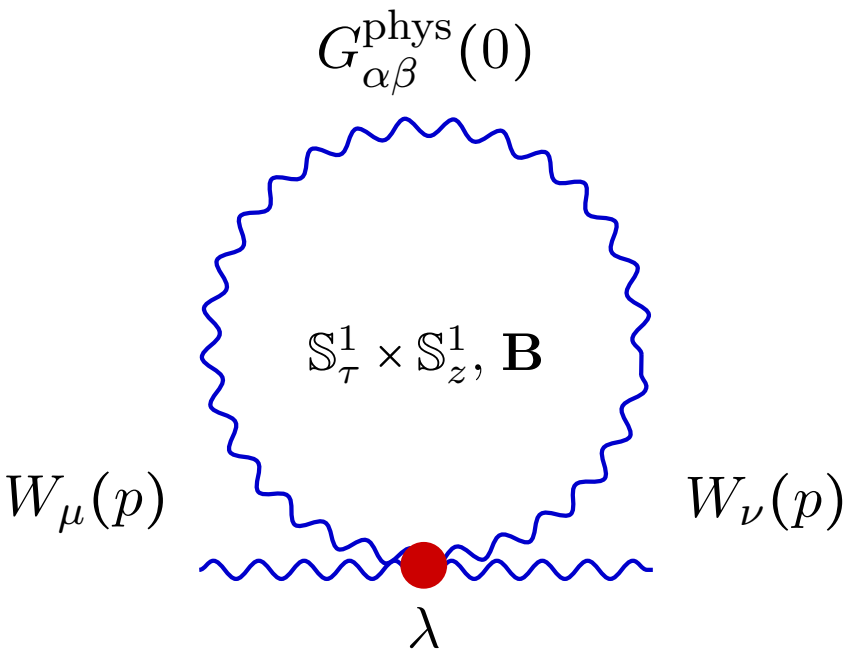
\begin{figure}[htbp]
\centering
\begin{tikzpicture}[scale=1.5]
    
    \coordinate (V) at (-0.01, 0.17);

    \draw[thick, blue!80!black, decorate, decoration={snake, amplitude=0.6mm, segment length=3mm}] (-1.0, 0.15) -- (-0.05, 0.15);
    \node at (-1.5, 0.45) {$W_\mu(p)$};

    \draw[thick, blue!80!black, decorate, decoration={snake, amplitude=0.6mm, segment length=3mm}] (0.05, 0.15) -- (1.0, 0.15);
    \node at (1.5, 0.45) {$W_\nu(p)$};

    \draw[thick, blue!80!black, decorate, decoration={snake, amplitude=0.6mm, segment length=3.14mm}] (0, 1.1) circle (0.95cm);

    \filldraw[red!80!black] (V) circle (2.8pt);
    \node[below=4pt] at (V) {$\lambda$};

    \node[above] at (0, 2.15) {$G_{\alpha\beta}^{\text{phys}}(0)$};

    \node[fill=white, fill opacity=0.85, text opacity=1, inner sep=2.5pt, rounded corners=2pt] at (0, 1.1) {\small $\mathbb{S}_\tau^1 \times \mathbb{S}_z^1, \, {\bf{B}}$};
\end{tikzpicture}
\caption{
One-loop amputated self-energy tadpole diagram generated by the quartic vector self-interaction,
evaluated at zero external momentum. The closed loop represents the coincident-point propagator, whose Lorentz trace $\mathrm{Tr}[G_{\alpha\beta}^{\mathrm{phys}}(0)]$ is used in the effective scalar mass correction prescription of Eq.~\eqref{eq:mass_shift_def}, incorporating the background magnetic field $\mathbf{B}=B\hat{\mathbf{z}}$ and toroidal boundary conditions.
}
\label{fig:tadpole_diagram}
\end{figure}

For simplicity, and to quantify the combined effects of the toroidal geometry, magnetic field, and finite temperature, we focus on the trace of the physical Proca propagator at coincident points. Following the functional self-consistent mass approach in self-interacting field theories under magnetic backgrounds~\cite{Lawrie}, we adopt an effective mean-field prescription in which the tadpole contribution
generated by the quartic vector self-interaction $\mathcal{L}_{\mathrm{int}} =\frac{\lambda}{4}(W_\mu^\dagger W_\mu)^2$ is characterized by a scalar correction to the squared
mass parameter, defined as (see Figure~\ref{fig:tadpole_diagram})
\begin{equation}
m^2 = m_0^2 + \lambda \text{Tr}[G_{\mu\nu}^{\text{phys}}(0)],
\label{eq:mass_shift_def}
\end{equation}
where $m_0$ is the bare mass and $\lambda>0$ is the dimensionless quartic coupling constant. Evaluating this
correction with the unperturbed background propagator avoids the subtleties associated with a self-consistent
gap equation~\cite{AmelinoCamelia1993}. This prescription provides an effective scalar characterization of the one-loop correction without resolving the individual polarization-dependent contributions to the tensor
self-energy.

This prescription is used to investigate how the compactified
topology modifies the quadratic coefficient of the effective
Ginzburg--Landau free-energy density. It provides a one-loop
estimate of the topology-dependent mass correction within the
adopted framework and is not intended as a derivation of the
full nonperturbative Proca self-energy.

\subsection{Evaluation of Tensor Traces}
\label{sec:tensor_traces}

To calculate the traces, we decompose the Euclidean metric tensor into longitudinal and transverse projectors:
\begin{equation}
\delta_{\mu\nu} = \delta_{\mu\nu}^{||} + \delta_{\mu\nu}^{\perp}, \qquad \delta_{\mu\nu}^{||}=\text{diag}(1,0,0,1), \qquad \delta_{\mu\nu}^{\perp}=\text{diag}(0,1,1,0),
\end{equation}
such that $\text{Tr}(\delta_{\mu\nu}^{||})=2$ and $\text{Tr}(\delta_{\mu\nu}^{\perp})=2$.

\vspace{0.75cm}

\noindent \textbf{(a) Trace of $M_{\mu\nu}(S)$:} The metric structure $M_{\mu\nu}(S)$ is defined as
\begin{equation}
M_{\mu\nu}(S) = \delta_{\mu\nu}^{||} + \delta_{\mu\nu}^{\perp}\cosh(2\omega S) - i\frac{eF_{\mu\nu}}{\omega}\sinh(2\omega S).
\end{equation}
Taking the trace and noting that $F_{\mu\mu}=0$, we obtain
\begin{equation}
\text{Tr}[M_{\mu\nu}(S)] = \text{Tr}(\delta_{\mu\nu}^{||}) + \text{Tr}(\delta_{\mu\nu}^{\perp})\cosh(2\omega S) = 2 + 2\cosh(2\omega S).
\end{equation}

\vspace{0.75cm}

\noindent \textbf{(b) Trace of $\mathcal{P}_{\mu}(S)\overline{\mathcal{P}}_{\nu}(S)$:} The operators are defined as
\begin{equation}
\mathcal{P}_{\mu}(S) = p_{\mu} - i\frac{eF_{\mu\alpha}}{\omega}p_{\alpha}\tanh(\omega S), \qquad \overline{\mathcal{P}}_{\nu}(S) = p_{\nu} - i p_{\beta}\frac{eF_{\beta\nu}}{\omega}\tanh(\omega S).
\end{equation}
Contracting $\delta_{\mu\nu}\mathcal{P}_{\mu}(S)\overline{\mathcal{P}}_{\nu}(S)$ yields:
\begin{equation}
\mathcal{P}_{\mu}\overline{\mathcal{P}}_{\mu} = p_{\mu}p_{\mu} - i\frac{e}{\omega}\tanh(\omega S)\left(F_{\mu\alpha}p_{\alpha}p_{\mu}+p_{\beta}F_{\beta\mu}p_{\mu}\right) - \frac{e^{2}}{\omega^{2}}\tanh^{2}(\omega S)F_{\mu\alpha}F_{\beta\mu}p_{\alpha}p_{\beta}.
\end{equation}
Notice that terms linear in $F$ vanish identically by symmetry ($F_{\mu\alpha}p_{\alpha}p_{\mu}=0$). For the quadratic term, since $F_{\mu\alpha}F_{\beta\mu}=(F^{2})_{\alpha\beta}=-B^{2}\delta_{\alpha\beta}^{\perp}$, we have
\begin{equation}
-\frac{e^{2}}{\omega^{2}}\tanh^{2}(\omega S)(-B^{2}\delta_{\alpha\beta}^{\perp})p_{\alpha}p_{\beta} = p_{\perp}^{2}\tanh^{2}(\omega S).
\end{equation}
Summing the parallel and transverse momentum components, we obtain:
\begin{equation}
\text{Tr}[\mathcal{P}_{\mu}(S)\overline{\mathcal{P}}_{\nu}(S)] = p_{||}^{2} + p_{\perp}^{2}\left[1+\tanh^{2}(\omega S)\right],
\end{equation}
being $p_{\parallel}$ and $p_{\perp}$ defined in Eq.~(\ref{p}).

\vspace{0.75cm}

\noindent \textbf{(c) Trace of $N_{\mu\nu}(S)$:} The operator $N_{\mu\nu}(S)$ reads $N_{\mu\nu}(S) = \frac{1}{2}\left[ieF_{\mu\nu}-\omega\tanh(\omega S)\delta_{\mu\nu}^{\perp}\right]$. Contracting with $\delta_{\mu\nu}$ gives:
\begin{equation}
\text{Tr}[N_{\mu\nu}(S)] = \frac{1}{2}\left[-\omega\tanh(\omega S)\text{Tr}(\delta_{\mu\nu}^{\perp})\right] = -\omega\tanh(\omega S).
\end{equation}
The three tensor traces obtained above determine the integrand
required for the coincident physical propagator. We now combine
them and perform the transverse momentum integration to obtain
the explicit proper-time expression for its trace.

\subsection{Explicit Evaluation of $\text{Tr}[G_{\mu\nu}^{\text{phys}}(0)]$}
\label{sec:explicit_trace_evaluation}

The trace of the coincident propagator can then be written as:
\begin{align}
\text{Tr}[G_{\mu\nu}^{\text{phys}}(0)] &= \frac{1}{\beta L_{z}}\int_{0}^{\infty}\frac{dS}{\cosh(\omega S)}\sum_{n_{\tau}=-\infty}^{+\infty}\sum_{n_{z}=-\infty}^{+\infty}\exp[-S(m_{0}^{2}+p_{||}^{2})] \nonumber \\
& \times \int\frac{d^{2}p_{\perp}}{(2\pi)^{2}}\exp\left[-\frac{\tanh(\omega S)}{\omega}p_{\perp}^{2}\right]\mathcal{T}(S,p_{||},p_{\perp}),
\end{align}
where the integrand trace factor $\mathcal{T}(S,p_{||},p_{\perp})$ is defined as:
\begin{equation}
\mathcal{T}(S,p_{||},p_{\perp}) \equiv \text{Tr}[M_{\mu\nu}(S)] + \frac{1}{m_{0}^{2}}\left\{\text{Tr}[\mathcal{P}_{\mu}(S)\overline{\mathcal{P}}_{\nu}(S)] + \text{Tr}[N_{\mu\nu}(S)]\frac{}{}\right\}.
\end{equation}
Substituting the explicit trace expressions, $\mathcal{T}(S,p_{||},p_{\perp})$ takes the form:
\begin{equation}
\mathcal{T}(S,p_{||},p_{\perp}) = \left[2 + 2\cosh(2\omega S)\right] + \frac{1}{m_{0}^{2}}\left\{p_{||}^{2} - \omega\tanh(\omega S) + p_{\perp}^{2}\left[1+\tanh^{2}(\omega S)\right]\right\}.
\end{equation}

Employing standard Gaussian integration identities:
\begin{equation}
\int\frac{d^{2}p_{\perp}}{(2\pi)^{2}}\exp\left[-\frac{\tanh(\omega S)}{\omega}p_{\perp}^{2}\right] = \frac{\omega}{4\pi\tanh(\omega S)},
\end{equation}
\begin{equation}
\int\frac{d^{2}p_{\perp}}{(2\pi)^{2}}p_{\perp}^{2}\exp\left[-\frac{\tanh(\omega S)}{\omega}p_{\perp}^{2}\right] = \frac{\omega^{2}}{4\pi\tanh^{2}(\omega S)},
\end{equation}
the transverse integration simplifies as:
\begin{equation}
-\omega\tanh(\omega S) + \frac{\omega\left[1+\tanh^{2}(\omega S)\right]}{\tanh(\omega S)} = \omega\coth(\omega S).
\end{equation}

Combining these results, we arrive at the form for the coincident propagator trace:
\begin{align}
\text{Tr}[G_{\mu\nu}^{\text{phys}}(0)] &= \frac{1}{\beta L_{z}}\frac{\omega}{4\pi}\int_{0}^{\infty}dS\frac{\exp(-Sm_{0}^{2})}{\sinh(\omega S)} \nonumber \\
&\times \sum_{n_{\tau}=-\infty}^{+\infty}\sum_{n_{z}=-\infty}^{+\infty} \left\{\left[4\cosh^{2}(\omega S)+\frac{\omega\coth(\omega S)}{m_{0}^{2}}\right]+\frac{1}{m_{0}^{2}}p_{||}^{2}\right\}\exp\left(-S p_{||}^{2}\right).
\end{align}
Using hyperbolic identities and a derivative with respect to the proper-time $S$, we obtain:
\begin{align}
\text{Tr}[G_{\mu\nu}^{\text{phys}}(0)] &= \frac{1}{\beta L_{z}}\frac{\omega}{4\pi}\int_{0}^{\infty}dS\frac{\exp(-S m_{0}^{2})}{\sinh(\omega S)} \nonumber \\
&\times \left\{\left[4\cosh^{2}(\omega S)+\frac{\omega\coth(\omega S)}{m_{0}^{2}}\right] - \frac{1}{m_{0}^{2}}\frac{\partial}{\partial S}\right\}\sum_{n_{\tau}=-\infty}^{+\infty}\sum_{n_{z}=-\infty}^{+\infty}\exp\left(-Sp_{||}^{2}\right),
\end{align}
again, $p_{\parallel}$ is defined in Eq.~(\ref{p}).

\subsection{Proper-Time and Winding Resummation}
\label{sec:winding_resummation}

To reorganize discrete Matsubara sums into distinct winding sectors, we apply the Jacobi identity \cite{Elizalde2012}:
\begin{equation}
\sum_{n=-\infty}^{+\infty}\exp[-a(n-\eta)^{2}] = \sqrt{\frac{\pi}{a}}\sum_{w=-\infty}^{+\infty}\exp(-\pi^{2}w^{2}/a)\exp(2\pi i\eta w),
\end{equation}
with $(a,\eta)\in\mathbb{C}$ such that $\text{Re}(a) > 0$. Applying this to the temporal and longitudinal directions, we find
\begin{equation}
\sum_{n_{\tau}=-\infty}^{+\infty}\exp[-S(\omega_{n_{\tau}})^{2}] = \frac{\beta}{2\sqrt{\pi S}}\sum_{w_{\tau}=-\infty}^{+\infty}\exp\left(-\frac{\beta^{2}w_{\tau}^{2}}{4S}\right),
\end{equation}
\begin{equation}
\sum_{n_{z}=-\infty}^{+\infty}\exp[-S(\omega_{n_{z}})^{2}] = \frac{L_{z}}{2\sqrt{\pi S}}\sum_{w_{z}=-\infty}^{+\infty}\exp\left(-\frac{L_{z}^{2}w_{z}^{2}}{4S}-i\pi \alpha_{z}w_{z}\right).
\end{equation}

Substituting these transformations into the propagator trace gives:
\begin{align}
\text{Tr}[G_{\mu\nu}^{\text{phys}}(0)] &= \frac{\omega}{16\pi^{2}}\int_{0}^{\infty}dS\frac{\exp(-S m_{0}^{2})}{\sinh(\omega S)} \nonumber \\
&\times \left\{\left[4\cosh^{2}(\omega S)+\frac{\omega\coth(\omega S)}{m_{0}^{2}}\right]-\frac{1}{m_{0}^{2}}\frac{\partial}{\partial S}\right\} \sum_{w_{\tau}=-\infty}^{+\infty}\sum_{w_{z}=-\infty}^{+\infty}\left[\frac{\exp(-\Omega/4S)}{S}\right] e^{-i \pi \alpha_{z}w_{z}},
\end{align}
where $\Omega \equiv \beta^{2}w_{\tau}^{2}+L_{z}^{2}w_{z}^{2}$. 

We see that discrete momentum sums are reorganized in terms of dual winding indices $(w_{\tau},w_{z})\in\mathbb{Z}^{2}$. Thus, the Proca field is represented as a sum over distinct winding sectors indexed by integers $(w_{\tau},w_{z})\in\mathbb{Z}^{2}$. Here, $w_{\tau}$ quantifies the temporal winding number around the thermal manifold $\mathbb{S}_{\tau}^{1}$ parameterizing thermal excitations, while $w_{z}$ captures the spatial winding number along $\mathbb{S}_{z}^{1}$ encoding boundary conditions and finite-size corrections.

Acting with the differential operator on the proper-time structure yields:
\begin{equation}
\frac{\partial}{\partial S}\left[\frac{\exp(-\Omega/4S)}{S}\right] = \left[\frac{\exp(-\Omega/4S)}{S}\right]\left(-\frac{1}{S}+\frac{\Omega}{4S^{2}}\right).
\end{equation}
Thus, the coincident-point trace of the physical propagator is compactly expressed as:
\begin{align}
\text{Tr}[G_{\mu\nu}^{\text{phys}}(0)] &= \frac{\omega}{16\pi^{2}}\int_{0}^{\infty}dS\frac{\exp(-Sm_{0}^{2})}{\sinh(\omega S)} \nonumber \\
&\times \sum_{w_{\tau}=-\infty}^{+\infty}\sum_{w_{z}=-\infty}^{+\infty} \left\{4\cosh^{2}(\omega S)+\frac{\omega\coth(\omega S)}{m_{0}^{2}}+\frac{1}{m_{0}^{2}}\left(\frac{1}{S}-\frac{\Omega}{4S^{2}}\right)\right\} \nonumber \\
&\times \left[\frac{\exp(-\Omega/4S)}{S}\right] \,\exp{(-i\pi \alpha_{z}w_{z})}.
\label{5.31}
\end{align}

Equation~(\ref{5.31}) expresses the coincident propagator trace as a sum
over temporal and spatial winding sectors. The zero-winding
contribution can now be isolated from the nonzero-winding terms,
allowing the vacuum contribution to be separated from the
finite-temperature and finite-size corrections.

\subsection{Vacuum Isolation and 1-Loop Mass Shift}
\label{sec:vacuum_isolation}

Isolating the zero-mode sector $(w_{\tau}=w_{z}=0)$ and mapping discrete sums onto positive integers $(1,+\infty)$ via reflection symmetry $w\to -w$, the total trace splits as:
\begin{equation}
\text{Tr}[G_{\mu\nu}^{\text{phys}}(0)] = \text{Tr}[G_{\mu\nu}^{\text{vac}}(0)] + \text{Tr}[G_{\mu\nu}^{\text{top}}(0)],
\end{equation}
where the explicit vacuum contribution corresponds to:
\begin{equation}
\text{Tr}[G_{\mu\nu}^{\text{vac}}(0)] = \frac{\omega}{16\pi^{2}}\int_{0}^{\infty}dS\frac{\exp(-S m_{0}^{2})}{S\sinh(\omega S)}\left[4\cosh^{2}(\omega S)+\frac{\omega\coth(\omega S)}{m_{0}^{2}}+\frac{1}{m_{0}^{2}S}\right].
\end{equation}
The vacuum term contains ultraviolet divergences. As our interest lies strictly in topological and thermal-magnetic shifts, this divergent zero-point term is subtracted.

The remaining topological corrections $\text{Tr}[G_{\mu\nu}^{\text{top}}(0)]$ factorize into pure thermal, pure boundary, and mixed topological sectors:
\begin{align}
\text{Tr}[G_{\mu\nu}^{\text{top}}(0)] &= \frac{2\omega}{16\pi^{2}}\sum_{w_{\tau}=1}^{+\infty}\int_{0}^{\infty}dS\frac{\exp(-S m_{0}^{2})}{S\sinh(\omega S)}\exp\left[-\frac{\beta^{2}w_{\tau}^{2}}{4S}\right] \nonumber \\
&\times \left\{4\cosh^{2}(\omega S)+\frac{1}{m_{0}^{2}}\left[\omega\coth(\omega S)+\frac{1}{S}-\frac{\beta^{2}w_{\tau}^{2}}{4S^{2}}\right]\right\} \nonumber \\
&+ \frac{2\omega}{16\pi^{2}}\sum_{w_{z}=1}^{+\infty}\int_{0}^{\infty}dS\frac{\exp(-S m_{0}^{2})}{S\sinh(\omega S)}\cos{(\pi \alpha_z w_z)}\exp\left[-\frac{L_{z}^{2}w_{z}^{2}}{4S}\right] \nonumber \\
&\times \left\{4\cosh^{2}(\omega S)+\frac{1}{m_{0}^{2}}\left[\omega\coth(\omega S)+\frac{1}{S}-\frac{L_{z}^{2}w_{z}^{2}}{4S^{2}}\right]\right\} \nonumber \\
&+ \frac{4\omega}{16\pi^{2}}\sum_{w_{\tau}=1}^{+\infty}\sum_{w_{z}=1}^{+\infty}\int_{0}^{\infty}dS\frac{\exp(-Sm_{0}^{2})}{S\sinh(\omega S)}\cos{(\pi \alpha_z w_z)}\exp\left[-\frac{\beta^{2}w_{\tau}^{2}+L_{z}^{2}w_{z}^{2}}{4S}\right] \nonumber \\
&\times \left\{4\cosh^{2}(\omega S)+\frac{1}{m_{0}^{2}}\left[\omega\coth(\omega S)+\frac{1}{S}-\frac{\beta^{2}w_{\tau}^{2}+L_{z}^{2}w_{z}^{2}}{4S^{2}}\right]\right\}.
\label{5.34}
\end{align}

Equation~(\ref{5.34}) separates the nonzero-winding contribution into
thermal, spatial-boundary, and mixed sectors. In the following,
we express these contributions in dimensionless variables and
examine the convergence of their proper-time integrals.

\subsection{Dimensionless Variables and Asymptotic Limits}
\label{sec:dimensionless_variables}

We introduce dimensionless variables normalized by the bare mass scale $m_0$:
\begin{equation}
s \equiv m_{0}^{2}S, \qquad t \equiv \frac{1}{\beta m_{0}}, \qquad b \equiv \frac{\omega}{m_{0}^{2}}, \qquad l_{z} \equiv m_{0}L_{z}.
\end{equation}
The 1-loop effective mass parameter $m^2$ is then expressed as:
\begin{align}
m^{2}(t,l_{z},\alpha_{z},b) = m_{0}^{2}\left[1 + \lambda\, \mathcal{I}_{\text{top}}(t,l_{z},\alpha_{z},b)\right],
\label{massa2}
\end{align}
where $\mathcal{I}_{\text{top}} = \mathcal{I}_{\text{thermal}} + \mathcal{I}_{\text{boundary}} + \mathcal{I}_{\text{mixed}}$, with individual contributions given by:
\begin{align}
\mathcal{I}_{\text{thermal}} &= \frac{2b}{16\pi^{2}}\sum_{w_{\tau}=1}^{+\infty}\int_{0}^{\infty}ds\frac{\exp(-s)}{s\sinh(bs)}\exp\left[-\frac{w_{\tau}^{2}}{4st^{2}}\right] \nonumber \\
&\times \left\{4\cosh^{2}(bs)+b\coth(bs)+\frac{1}{s}-\frac{w_{\tau}^{2}}{4s^{2}t^{2}}\right\},
\label{eq:I_thermal}
\end{align}
\begin{align}
\mathcal{I}_{\text{boundary}} &= \frac{2b}{16\pi^{2}}\sum_{w_{z}=1}^{+\infty}\cos(w_{z}\alpha_{z}\pi)\int_{0}^{\infty}ds\frac{\exp(-s)}{s\sinh(bs)}\exp\left[-\frac{w_{z}^{2}l_{z}^{2}}{4s}\right] \nonumber \\
&\times\left\{4\cosh^{2}(bs)+b\coth(bs)+\frac{1}{s}-\frac{w_{z}^{2}l_{z}^{2}}{4s^{2}}\right\},
\label{eq:I_boundary}
\end{align}
\begin{align}
\mathcal{I}_{\text{mixed}} &= \frac{4b}{16\pi^{2}}\sum_{w_{\tau}=1}^{+\infty}\sum_{w_{z}=1}^{+\infty}\cos(w_{z}\alpha_{z}\pi)\int_{0}^{\infty}ds\frac{\exp(-s)}{s\sinh(bs)}\exp\left[-\frac{1}{4s}\left(\frac{w_{\tau}^{2}}{t^{2}}+w_{z}^{2}l_{z}^{2}\right)\right] \nonumber \\
&\times \left\{4\cosh^{2}(bs)+b\coth(bs)+\frac{1}{s}-\frac{w_{\tau}^{2}/t^{2}+w_{z}^{2}l_{z}^{2}}{4s^{2}}\right\}.
\label{eq:I_mixed}
\end{align}

Following the perturbative treatment discussed by Amelino-Camelia and Pi~\cite{AmelinoCamelia1993}, we evaluate the leading correction using the unperturbed background propagator. This approach avoids the spurious higher-order nonlinearities and nonperturbative artifacts that may arise from incompletely implemented self-consistent gap equations. Within the effective prescription adopted here, it provides a one-loop estimate of the thermal, magnetic, and finite-size contributions to the squared mass parameter.

We analyze the convergence behavior over real proper-time parameter $s \in [0,\infty]$:
\begin{enumerate}
    \item \textbf{Ultraviolet Limit ($s\to 0$):} All non-zero winding sectors ($w_{\tau}\ge 1$ or $w_{z}\ge 1$) contain exponential damping factors $\exp(-w^2/4s)$. As $s\to 0^+$, these vanish faster than any algebraic power of $s$, ensuring that all topological corrections are strictly UV-finite.
    \item \textbf{Infrared Limit ($s\to\infty$):} For large proper-time values ($s\gg 1$), the integrand scales as 
\begin{align}
    \frac{\exp(-s)}{s\sinh(bs)}\{4\cosh^2(bs)+\cdots\} \propto \frac{1}{s}\exp[-(1-b)s].
\end{align}    
    For sub-critical magnetic fields $0 < b < 1$, the exponent $-(1-b)$ is strictly negative, ensuring exponential convergence of the proper-time integration.
\end{enumerate}
Thus, for $0<b<1$, the nonzero-winding contributions are ultraviolet
finite and the large-proper-time integrals are exponentially
convergent. These results provide the finite, dimensionless
topological correction used in the mean-field analysis below.

\subsection{Ginzburg-Landau Free Energy Density and Thermodynamic Phase Structure}
\label{sec:ginzburg_landau}

To explore the possible phase structure of the magnetized
Proca gas, we introduce the scalar quantity
$\varphi^2 \equiv \langle W_\mu^\dagger W_\mu\rangle_\beta$
as a phenomenological order parameter within the adopted
mean-field description (here, the quantity $\langle \,  \, \rangle_{\beta}$ means thermal average on grand canonical ensemble). The corresponding Ginzburg--Landau
free-energy density is written as~\cite{Landau1969}
\begin{align}
\mathcal{F}[\varphi] = \mathcal{F}_0 + m^2 \varphi^2 + \lambda \, \varphi^4,
\label{GL}
\end{align}
where $\mathcal{F}_0$ represents the free energy density of the reference symmetric configuration, $m^2$ is the corrected mass parameter computed in Eq.~(\ref{massa2}), and $\lambda$ is the dimensionless quartic coupling introduced in Eq.~(\ref{eq:mass_shift_def}).

Therefore, the effective Ginzburg--Landau free energy density in terms of the dimensionless scalar order parameter $\phi \to \varphi / m_0$, is written as
\begin{equation}
\frac{\Delta\mathcal{F}}{m_0^4} = (1 + \lambda \,\mathcal{I}_{\text{top}})\,\phi^2 + \lambda \,\phi^4,
\label{eq:dimensionless_GL}
\end{equation}
where $\Delta\mathcal{F} \equiv \mathcal{F} - \mathcal{F}_0$.

Minimizing the free energy difference with respect to the order parameter gives
\begin{equation}
\phi_{\text{min}} = 
\begin{cases} 
0, & (1 +\lambda \, \mathcal{I}_{\text{top}}) \ge 0, \\[8pt]
\pm\sqrt{-\dfrac{(1 + \lambda \,\mathcal{I}_{\text{top}})}{2\lambda}}, & (1 + \lambda \, \mathcal{I}_{\text{top}}) < 0,
\end{cases}
\,\,\,
\therefore \,\,\,\Delta \mathcal{F} / m_{0}^{4} = 
\begin{cases} 
0, & (1 + \lambda \, \mathcal{I}_{\text{top}}) \ge 0, \\[8pt]
-\dfrac{(1 + \lambda \, \mathcal{I}_{\text{top}})^2}{4\lambda}, & (1 + \lambda \, \mathcal{I}_{\text{top}}) < 0.
\end{cases}
\label{eq:GL_minima_and_deltaF}
\end{equation}

The sign of the quadratic coefficient in Eq.~(\ref{eq:dimensionless_GL}) determines
the location of the minimum of the adopted Ginzburg--Landau
free-energy density. For a nonnegative coefficient, the
minimum occurs at $\phi=0$, corresponding to the
disordered phase of the model. When the coefficient becomes
negative, a nonzero minimum develops continuously, defining
the ordered phase within this mean-field description.
Phenomenologically, this ordered phase may be interpreted
as a possible phase of charged $W^\pm$-boson condensation,
whereas the disordered phase corresponds to the quantum-gas
regime of the Proca particles. The condition
$1+\lambda I_{\mathrm{top}}=0$ marks the mean-field critical
threshold. For $\lambda>0$, the continuous onset of the
nonzero minimum characterizes a second-order phase
transition within the adopted Ginzburg--Landau model.
This interpretation is qualitatively reminiscent of the
Nielsen--Olesen scenario~\cite{Ambjorn1989}, although
establishing the microscopic nature and spatial structure
of the condensate lies beyond the scope of the present work
(see also Refs.~\cite{Chernodub2013_Vortex,PRL2023_Chernodub}).

\subsection{Phase Transition}

Let us analyze the phase structure of the model. We choose $\lambda=16\pi^2$ as the fixed coupling constant.

\begin{figure}
\centering
\includegraphics[{width=6.45cm}]{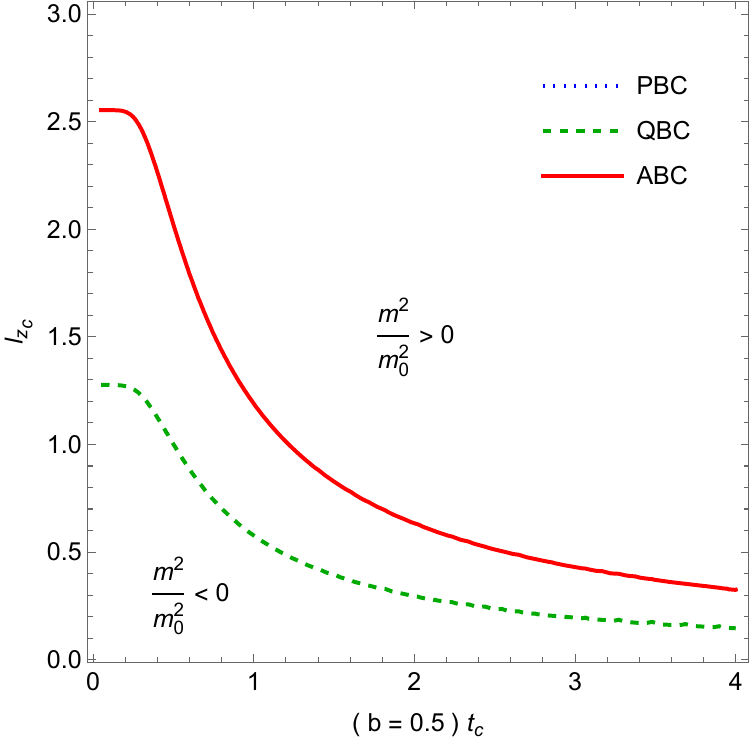}
\includegraphics[{width=6.45cm}]{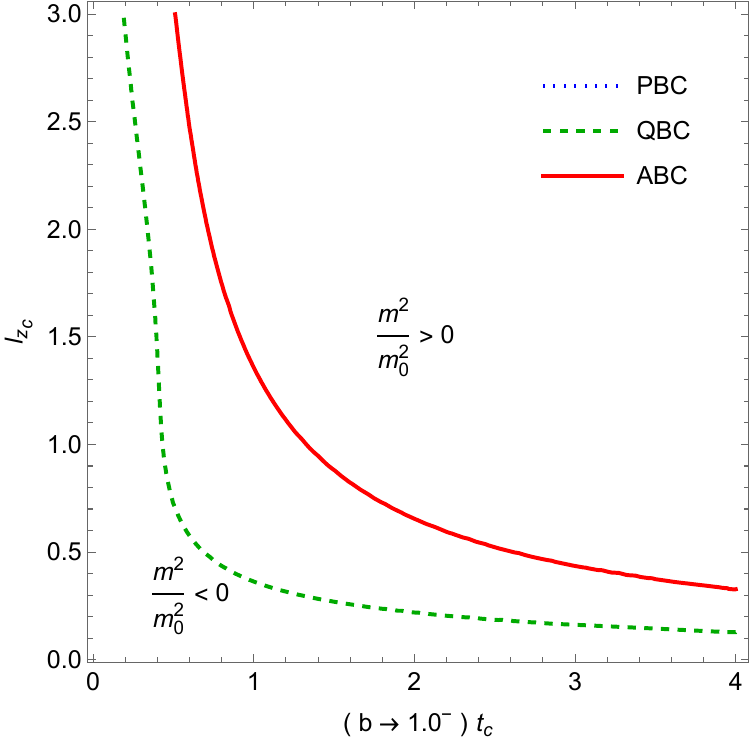} \\
 \caption{Mean-field criticality diagram obtained from
    the condition $m^2/m_0^2=1+\lambda I_{\mathrm{top}}=0$. The two panels correspond to
    $b=0.5$ and $b \rightarrow 1.0^{-}$. The curves distinguish periodic
    (PBC), quasi-periodic (QBC), and anti-periodic (ABC)
    boundary conditions along the compactified longitudinal
    direction. The regions with $m^2/m_0^2<0$ identify the
    ordered minima of the adopted Ginzburg--Landau
    mean-field model, whereas regions with
    $m^2/m_0^2>0$ correspond to the symmetric minimum.
    The curves locate the mean-field instability threshold; note that no solution was found for the PBC case.}
    \label{fig:criticality}
\end{figure}

Figure~\ref{fig:criticality} displays the mean-field
instability threshold as a function of the dimensionless
temperature and longitudinal size for two magnetic-field
strengths. The critical curves separate regions in which
the quadratic coefficient of the Ginzburg--Landau free
energy is positive from those in which it is negative.
Accordingly, the regions with $m^2/m_0^2<0$ correspond to
nonzero minima of the adopted mean-field free energy,
whereas those with $m^2/m_0^2>0$ correspond to the
symmetric minimum. The comparison between left and right panels illustrates
how the critical boundary depends on the magnetic field
and the spatial boundary condition. The value $b=0.99$
is used to approach the subcritical limit without
evaluating the proper-time integrals at $b=1.0$, where
infrared divergences appear. The figure establishes a boundary-condition-dependent
critical structure within the adopted mean-field model.
For the parameter ranges investigated, no critical solution
was found for PBC.

\begin{figure}
\centering
\includegraphics[{width=6.45cm}]{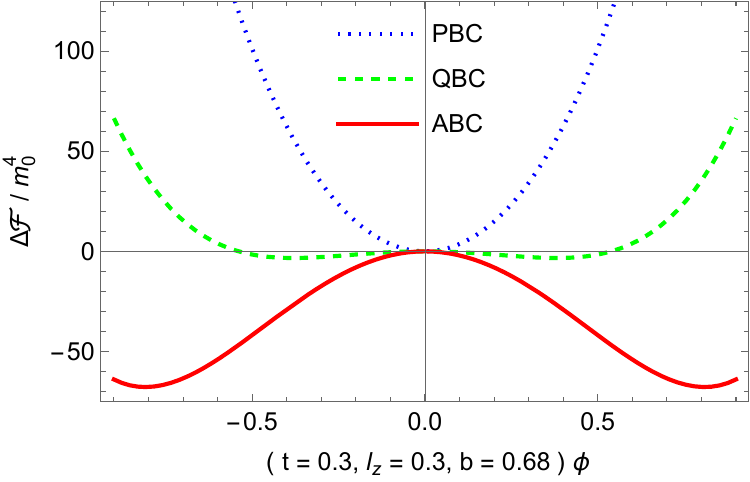}
\includegraphics[{width=6.45cm}]{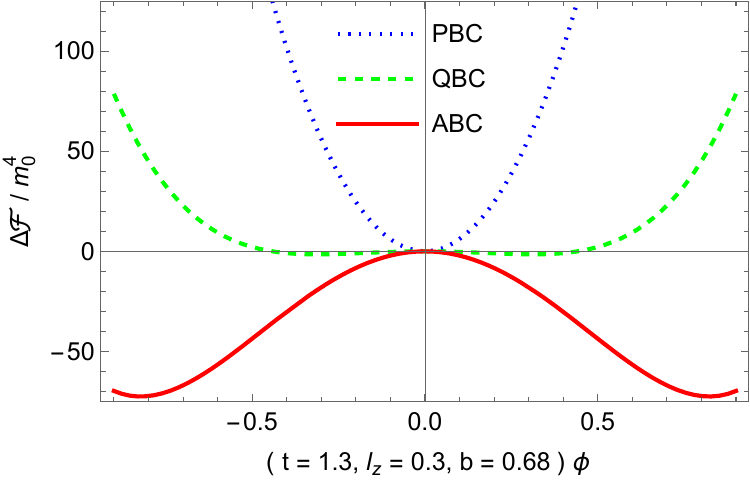} \\
\includegraphics[{width=6.45cm}]{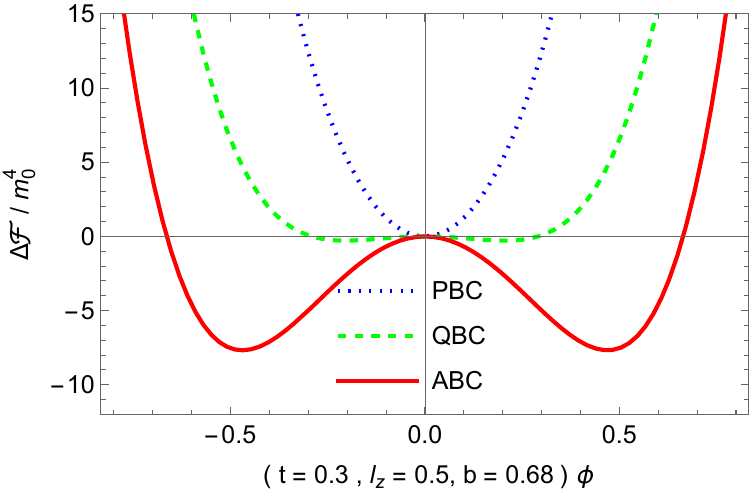}
\includegraphics[{width=6.45cm}]{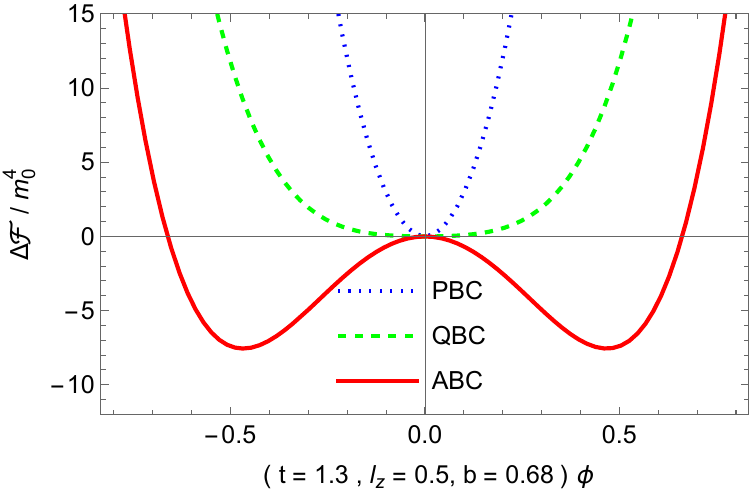} \\
  \caption{Dimensionless Ginzburg--Landau free energy
    density $\Delta\mathcal{F}/m_0^4$ as a function of the
    dimensionless order-parameter $\phi$ for
    periodic (PBC), quasi-periodic (QBC), and anti-periodic
    (ABC) boundary conditions. The panels compare
    $t=0.3$ and $t=1.3$ for $b=0.68$ and longitudinal
    sizes $l_z=0.3$ and $l_z=0.5$. A minimum at
    $\phi=0$ identifies the symmetric configuration,
    whereas minima at nonzero $\phi$ identify an
    ordered configuration.}
    \label{fig:GL-free-energy}
\label{fig:3}
\end{figure}

In Figure~\ref{fig:GL-free-energy}, we present the Ginzburg--Landau free energy density for different 
values of the temperature, finite longitudinal size, and boundary conditions. The numerical results show that the effective free-energy
profiles depend on the longitudinal size, temperature,
magnetic field, and spatial boundary conditions. For the
parameter sets displayed, decreasing the longitudinal size
deepens the nonzero minima, particularly for ABC. These
profiles illustrate the dependence of the mean-field
potential on the system parameters; the phase assignment
is determined by the location and value of its global
minimum.

\begin{figure}
\centering
\includegraphics[{width=6.45cm}]{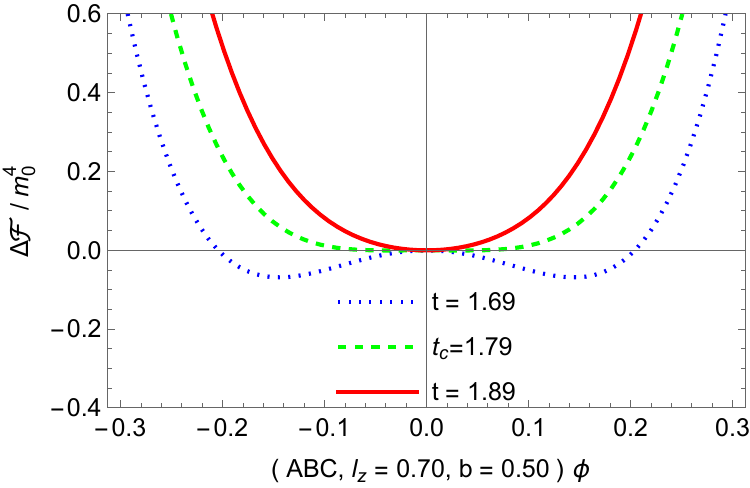}
\includegraphics[{width=6.45cm}]{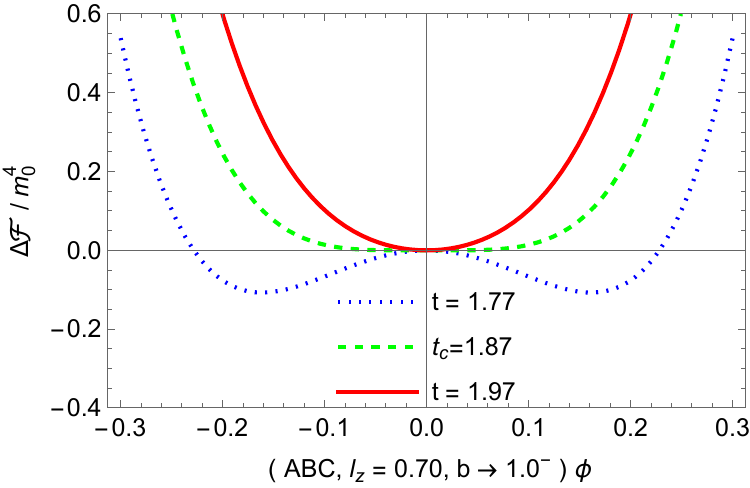} \\
\includegraphics[{width=6.45cm}]{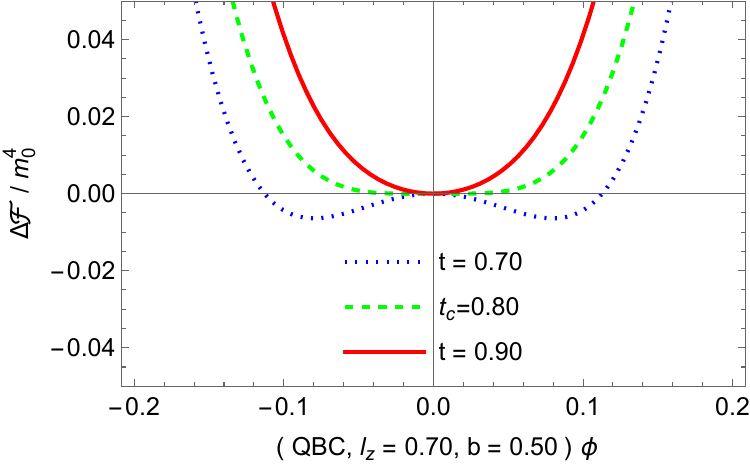}
\includegraphics[{width=6.45cm}]{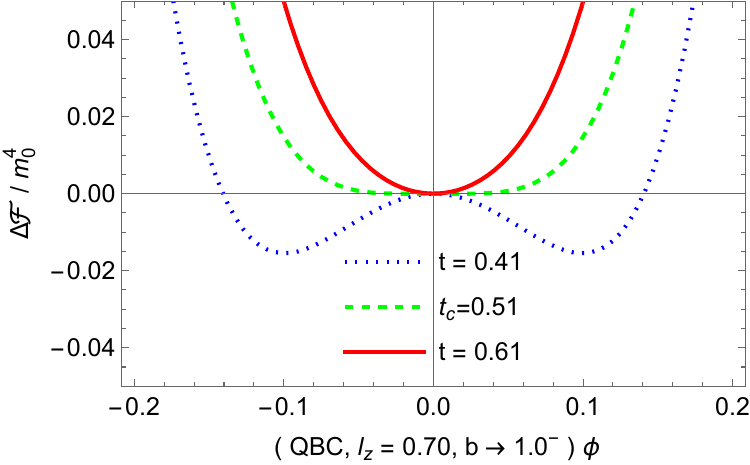} \\
\includegraphics[{width=6.45cm}]{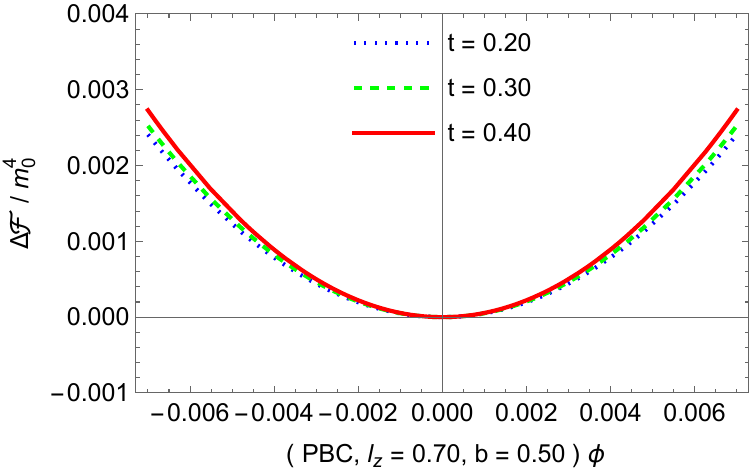}
\includegraphics[{width=6.45cm}]{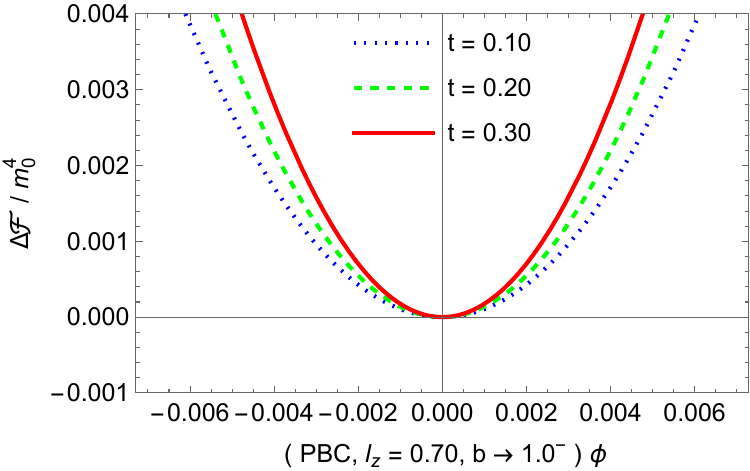} \\
\caption{Dimensionless Ginzburg--Landau free energy
    density $\Delta\mathcal{F}/m_0^4$ as a function of
    the dimensionless order-parameter $\phi$ for anti-periodic (ABC), quasi-periodic
    (QBC), and periodic (PBC) boundary conditions. The panels compare ABC, QBC and PBC for fixed $l_z=0.70$ at temperatures below,
    near, and above the corresponding critical values. Minima at nonzero $\phi$ indicate the ordered
    phase of the adopted mean-field model, while a
    minimum at $\phi=0$ indicates the symmetric
    phase. For the parameter values displayed, PBC exhibits only the
disordered minimum at $\phi=0$.}
    \label{fig:GL-temperature}
\end{figure}

Figure~\ref{fig:GL-temperature} provides a more direct comparison of the
temperature dependence of the mean-field minima. For the
ABC and QBC cases considered here, increasing the
temperature beyond the critical value $t_c$ leads to the
thermal restoration of the disordered phase, characterized
by $\phi_{\min}=0$. For $t<t_c$, the free-energy density
exhibits nonzero minima, corresponding to the ordered phase of the model.
For PBC, the minimum remains at $\phi=0$ for the
parameter ranges displayed, consistent with the absence
of a critical solution in Figure~\ref{fig:criticality}.

Our analysis reveals a sharp, boundary-selected phase structure across distinct topological regimes:
\begin{itemize}

\item \textbf{Periodic Boundary Conditions (PBC,
$\alpha_z=0$):}
The spatial winding phase is positive for every winding
sector, since $\cos(\pi\alpha_z w_z)=1$. For the parameter
ranges investigated, no critical solution was found, and
the adopted mean-field free energy retains its minimum at
$\phi=0$. Thus, within the present model, PBC is
associated with the disordered phase in the cases studied.

\item \textbf{Quasi-Periodic Boundary Conditions (QBC,
$\alpha_z=0.5$):}
For $\alpha_z=0.5$, all odd spatial winding sectors vanish
because $\cos(\pi w_z/2)=0$ for odd $w_z$. The surviving
even sectors alternate in sign according to
$\cos(\pi w_z/2)=(-1)^{w_z/2}$. Their competition can
produce a negative quadratic coefficient in the parameter
ranges considered, yielding nonzero minima of the adopted
mean-field free-energy density.

\item \textbf{Anti-Periodic Boundary Conditions (ABC,
$\alpha_z=1$):}
For $\alpha_z=1$, the spatial winding phase is
$\cos(\pi w_z)=(-1)^{w_z}$, and the fundamental spatial
winding sector has a negative phase factor. In the
parameter ranges investigated, the resulting mean-field
quadratic coefficient becomes negative, yielding nonzero
minima and a lower minimum free-energy density. This
behavior is qualitatively suggestive of vector-boson
condensation, although identifying the resulting state
with a Nielsen--Olesen condensate requires further
analysis of its microscopic and spatial structure.

\end{itemize}

These results show that the spatial boundary phase can
strongly influence the mass parameter and the resulting
mean-field phase structure. For the parameter ranges
investigated, PBC, QBC, and ABC exhibit distinct behavior
of the free-energy minima, reflecting the different
contributions of the spatial winding sectors.

\section{Conclusions}
\label{secVII}

In this work, we derived the exact Euclidean Green's function of a charged massive Proca field in a constant magnetic background. The construction was carried out in the vector Ritus basis, where the Proca operator becomes diagonal in the polarization sectors associated with the spin--field coupling.

The resulting propagator admits a proper-time representation in which the orbital dependence is entirely determined by the same scalar magnetic kernel that appears in the charged spin-zero problem, while the vector structure is encoded in the polarization projectors and in the corresponding magnetic shifts. This provides an exact representation of the charged Proca Green's function in terms of a universal orbital sector and a finite polarization structure. To the best of our knowledge, this provides a new Euclidean Ritus--Schwinger construction for the spin-one case, complementing the scalar and fermionic treatments developed in previous works.

After performing the Landau-level sum and expressing the propagator in proper-time form, we explicitly factored out the Schwinger phase, thereby identifying the translationally invariant kernel. This representation provides a convenient starting point for momentum-space calculations, particularly for evaluating the tadpole contribution associated with a quartic interaction vertex.

Through the construction of the propagator in the physical Proca subspace, we independently confirm a small discrepancy between the $W$ boson propagator shown here in Eq.~\eqref{eq:physical_proper_time_crosscheck} and the conventional literature~\cite{Mikheev_Book}. Such difference is found in the extended tensor structure and becomes relevant when performing self-energy or vertex correction calculations in the unitary gauge. We further extended the construction to a general $R_\xi$ gauge by decomposing the vector space into the gauge-longitudinal sector and its orthogonal complement. This decomposition allows a direct construction of the gauge-dependent propagator and recovers the physical Proca propagator in the unitary-gauge limit $\xi\to\infty$.

Furthermore, our implementation resolves a fundamental conceptual subtlety regarding the dimensionality of the physical subspace across the discrete Landau spectrum. By deriving the non-diagonal structure of the Lorenz constraint in the Appendix~\ref{app:constraint_derivation} and constructing the corresponding physical modes in Appendices~\ref{App:PhysicalSubspace} and~\ref{PhysicalSubspace}, we demonstrated that the use of a static geometric polarization basis successfully accounts for the magnetic-field-induced splitting of spin states. The spectrum truncation at the lowest orbital Landau level ($\ell=0$) dynamically isolates a single independent circular polarization mode, perfectly matching the state reduction verified in dynamic polarization frameworks. This algebraic equivalence bridges different quantization strategies and establishes the validity of our hybrid formulation.

As an application of the propagator, we implemented the generalized
Matsubara formalism in the compactified Euclidean-time and
longitudinal directions and obtained the topology-dependent
one-loop mass correction. Within the adopted Ginzburg--Landau
mean-field description, we then examined how the spatial boundary
conditions affect the resulting phase structure. For the parameter
ranges considered, periodic, quasi-periodic, and anti-periodic
boundary conditions exhibit distinct behaviors. This application
illustrates the utility of the physical Proca propagator in
finite-temperature and finite-size settings.

The results obtained here provide the essential framework for extending the analysis of charged massive vector fields to alternative backgrounds.

\acknowledgments

This work was partially supported by DGAPA-PAPIIT-UNAM under grant No.~IN116326 and by the Secretar\'\i a de Ciencia, Humanidades, Tecnolog\'\i a e Innovaci\'on (SECIHTI), Mexico, under fellowship No.~1184435.

\appendix
\section{Covariant Derivatives and Properties of Scalar Ritus Eigenfunctions}
\label{app:ritus_properties}

In this appendix, we derive the explicit action of the transverse covariant derivatives on the scalar Ritus eigenfunctions using the differential and recurrence relations of the normalized Hermite functions.

Let us begin by recalling the scalar Ritus eigenfunctions introduced in Sec.~\ref{secII}, Eq.~\eqref{eq:RitusExplicit}, which are given by
\begin{eqnarray*}
E_p^{(\ell)}(u)
=
\frac{\omega^{1/4}}{\sqrt{(2\pi)^3}}
\exp\!\left[
i\left(
p_\tau\tau
+p_zz
+\omega\zeta y
\right)
\right]
h_\ell(q),
\label{eq:AppA_RitusScalar}
\end{eqnarray*}
where $ \omega \equiv e B $. The dimensionless coordinate $q$ and the normalized Hermite functions $h_\ell(q)$ are given by
\begin{equation}
q = \sqrt{\omega}(x-\zeta), \qquad h_\ell(q) = \frac{e^{-q^2/2}}{\sqrt{2^\ell\ell!\sqrt{\pi}}} H_\ell(q).
\label{q}
\end{equation}

By utilizing the properties of the normalized Hermite functions, one obtains the standard ladder operations
\begin{align}
\left(\frac{d}{dq}+q\right) h_\ell(q) &= \sqrt{2\ell}\, h_{\ell-1}(q), \label{eq:HermiteLowerApp} \\
\left(\frac{d}{dq}-q\right) h_\ell(q) &= -\sqrt{2(\ell+1)}\, h_{\ell+1}(q). \label{eq:HermiteUpperApp}
\end{align}

The transverse covariant derivatives contain the explicit spatial derivatives and are specified by
\begin{eqnarray*}
D_x = \partial_x, \qquad D_y = \partial_y - i \,\omega\, x.
\label{eq:AppA_CovDerCartesia}
\end{eqnarray*}
When acting on the Ritus eigenfunctions, the $\partial_x$ derivative acts on the $q(x)$ coordinate via the chain rule, while the explicit $\partial_y$ derivative acts on the phase factor to yield $\partial_y E_p^{(\ell)} = i\omega\xi E_p^{(\ell)}$. Consequently, their action maps onto the dimensionless variable $q$ as
\begin{align}
D_x E_p^{(\ell)} &= \sqrt{\omega}\frac{d}{dq} E_p^{(\ell)}, \label{eq:AppA_Dx_action} \\
D_y E_p^{(\ell)} &= -i\sqrt{\omega}\,q\, E_p^{(\ell)}.
\label{eq:AppA_Dy_action}
\end{align}

Equations \eqref{eq:AppA_Dx_action} and \eqref{eq:AppA_Dy_action} completely define the behavior of the spatial derivatives on the basis functions. In particular, the differential operator $d/dq$ and the coordinate operator $q$ acting on the $E_p^{(\ell)}$ basis inherit the index-shifting structure directly from the underlying normalized Hermite functions $h_\ell(q)$. Under the algebraic truncation $h_{-1}(q) \equiv 0$, the vanishing of the lowest state is preserved under the lower step operation, which naturally ensures that the recurrence relations remain well-defined at the ground level $\ell=0$.

\section{Vector Ritus Expansion and Cartesian Derivation of the Proca Constraint}
\label{app:constraint_derivation}

In this appendix, we derive the non-diagonal algebraic constraint imposed by the covariant Lorenz condition, $D_\mu W_\mu = 0$, working strictly within the Cartesian representation of the transverse field components and the scalar Ritus basis.

\subsection{Expansion of the Proca Field}

The total vector Proca field is expanded in the complete vector Ritus basis as a summation over all orbital Landau levels $\ell$ and polarization modes $\lambda$ and integrations in continuous degrees of freedom
\begin{equation}
W_\mu(u) = \sum_\lambda \sumint dp\, c_\lambda^{(\ell)}(p)\, \epsilon_\mu^{(\lambda)} E_p^{(\ell)}(u),
\label{eq:AppB_expansion}
\end{equation}
where $c_\lambda^{(\ell)}(p)$ are the expansion coefficients. The temporal, longitudinal, and transverse polarization vectors are chosen as in Eq.~(\ref{eq:PolarizationVectors}).

By isolating each spacetime component $\mu$ in Eq.~\eqref{eq:AppB_expansion} and substituting the explicit entries of $\epsilon_\mu^{(\lambda)}$, the temporal and longitudinal fields take the forms
\begin{equation}
W_\tau(u) =  \sumint dp\, c_T^{(\ell)}(p) E_p^{(\ell)}(u), \qquad 
W_z(u) =  \sumint dp\, c_L^{(\ell)}(p) E_p^{(\ell)}(u).
\label{eq:AppB_Wtau_Wz}
\end{equation}

The transverse Cartesian components are expressed exactly as
\begin{align}
W_x(u) &= \frac{1}{\sqrt{2}}  \sumint dp\, \left[ c_-^{(\ell)}(p) + c_+^{(\ell)}(p) \right] E_p^{(\ell)}(u), \label{eq:AppB_Wx} \\
W_y(u) &= \frac{i}{\sqrt{2}}  \sumint dp\, \left[ c_-^{(\ell)}(p) - c_+^{(\ell)}(p) \right] E_p^{(\ell)}(u). \label{eq:AppB_Wy}
\end{align}

\subsection{Explicit Evaluation of the Divergence}

The Proca constraint corresponds to the vanishing of the quadridimensional divergence:
\begin{equation}
D_\tau W_\tau + D_x W_x + D_y W_y + D_z W_z = 0.
\label{eq:AppB_divergence_def}
\end{equation}

Noting that $D_\tau E_p^{(\ell)} = i p_\tau E_p^{(\ell)}$ and $D_z E_p^{(\ell)} = i p_z E_p^{(\ell)}$, the temporal and longitudinal contributions to the divergence over the mode expansions from Eq.~\eqref{eq:AppB_Wtau_Wz} reads
\begin{equation}
D_\tau W_\tau + D_z W_z =  \sumint dp\, \left[ i p_\tau c_T^{(\ell)}(p) + i p_z c_L^{(\ell)}(p) \right] E_p^{(\ell)}(u).
\label{eq:AppB_longitudinal_div}
\end{equation}

 Acting with $D_x$ on the field $W_x(u)$ in Eq.~\eqref{eq:AppB_Wx} yields, after we have using Eq.~(\ref{eq:AppA_Dx_action})
\begin{equation}
D_x W_x = \frac{\sqrt{\omega}}{\sqrt{2}}  \sumint dp\, \left[ c_-^{(\ell)}(p) + c_+^{(\ell)}(p) \right] \frac{d}{dq} E_p^{(\ell)}(u).
\label{eq:AppB_DxWx_eval}
\end{equation}
Next, acting with $D_y$ on the expression for $W_y(u)$ in Eq.~\eqref{eq:AppB_Wy} we obtain, after we have used Eq.~(\ref{eq:AppA_Dy_action})
\begin{equation}
D_y W_y = \frac{\sqrt{\omega}}{\sqrt{2}} \sumint dp\, \left[ c_-^{(\ell)}(p) - c_+^{(\ell)}(p) \right] q\,E_p^{(\ell)}(u).
\label{eq:AppB_DyWy_eval}
\end{equation}

Combining the last two equations, we have
\begin{equation}
D_x W_x + D_y W_y = \frac{\sqrt{\omega}}{\sqrt{2}}  \sumint dp\, \left\{ c_-^{(\ell)}(p) \left( \frac{d}{dq} + q \right) E_p^{(\ell)}(u) + c_+^{(\ell)}(p) \left( \frac{d}{dq} - q \right) E_p^{(\ell)}(u) \right\}.
\label{eq:AppB_transverse_sum_grouped}
\end{equation}

By invoking the fundamental ladder operations from Eqs.~(\ref{eq:HermiteLowerApp}) and (\ref{eq:HermiteUpperApp}), the differential and coordinate operators acting on the basis functions are cast as shifts in the Landau-level index:
\begin{equation}
D_x W_x + D_y W_y = \frac{\sqrt{\omega}}{\sqrt{2}}  \sumint dp\, \left\{ c_-^{(\ell)}(p) \sqrt{2\ell}\,E_p^{(\ell-1)}(u) - c_+^{(\ell)}(p) \sqrt{2(\ell+1)}\,E_p^{(\ell+1)}(u) \right\},
\label{eq:AppB_transverse_ladder_substituted}
\end{equation}
which reduces exactly to 
\begin{equation}
D_x W_x + D_y W_y =  \sumint dp\, \left[ \sqrt{\omega\ell}\,c_-^{(\ell)}(p) E_p^{(\ell-1)}(u) - \sqrt{\omega(\ell+1)}\,c_+^{(\ell)}(p) E_p^{(\ell+1)}(u) \right].
\label{eq:AppB_transverse_final}
\end{equation}

\subsection{Landau-Level Shifting and the Master Constraint Equation}

Substituting the temporal and longitudinal expansions (\ref{eq:AppB_longitudinal_div})
 and the transverse divergence \eqref{eq:AppB_transverse_final} back into the complete Lorenz condition \eqref{eq:AppB_divergence_def}, we obtain the full multi-level relation
\begin{align}
 \sumint dp\, \bigg[ ip_\tau c_T^{(\ell)}(p) + ip_z c_L^{(\ell)}(p) \bigg] E_p^{(\ell)}(u)
&+ \sumint dp\, \sqrt{\omega\ell}\, c_-^{(\ell)}(p)\, E_p^{(\ell-1)}(u) \nonumber\\
&-  \sumint dp\, \sqrt{\omega(\ell+1)}\, c_+^{(\ell)}(p)\, E_p^{(\ell+1)}(u) = 0.
\label{eq:AppB_constraint_raw}
\end{align}

To isolate the net algebraic coefficient for a single, arbitrary Landau level $\ell$, we perform an independent shifting of the dummy orbital indices within the transverse series. Specifically, we set $\ell \rightarrow \ell+1$ in the summation containing $c_-^{(\ell)}$, and $\ell \rightarrow \ell-1$ in the summation containing $c_+^{(\ell)}$. Taking into account that $E_p^{(-1)}(u) \equiv 0$ and imposing the condition $c_+^{(-1)} \equiv 0$, all terms can be factored under a single unified summation over $\ell \geq 0$. 

Thus, the integrand coefficient for each individual level in Eq.~(\ref{eq:AppB_constraint_raw}) must vanish identically, yielding the master recurrence relation for the Proca field [Eq.~(\ref{eq:PhysicalConstraint}) in the text]:
\begin{eqnarray*}
ip_\tau c_T^{(\ell)} + ip_z c_L^{(\ell)} + \sqrt{\omega(\ell+1)}\,c_-^{(\ell+1)} - \sqrt{\omega\ell}\,c_+^{(\ell-1)} = 0.
\label{eq:AppB_constraint}
\end{eqnarray*}

This last Equation demonstrates that the covariant Proca constraint is inherently non-diagonal in the Landau-level index, coupling the modes of a given level $\ell$ associated with the coefficients $c_T$ and $c_L$ to the transverse orbital modes of its immediate neighbors $\ell \pm 1$. 

\section{Physical Interpretation of the Lorenz Constraint}
\label{App:PhysicalSubspace}

In this appendix, we provide the detailed algebraic justification for the physical multiplet structure, the level-dependent counting of physical states, and the explicit construction of the vectorized Ritus modes.

\subsection{Physical Multiplet and Common Spectral Denominator}

As established in Sec.~\ref{subsec:PhysicalProcaSubspace}, the physical Landau-level index is defined by $l = \ell + 1$. Substituting this shifting into the master Lorenz constraint [Eq.~(\ref{eq:PhysicalConstraint})] yields the non-diagonal recurrence relation:
\begin{equation}
i p_\tau c_T^{(l-1)} + \sqrt{\omega l}\,c_-^{(l)} - \sqrt{\omega(l-1)}\,c_+^{(l-2)} + i p_z c_L^{(l-1)} = 0.
\label{eq:AppCConstraint}
\end{equation}

To understand how these neighboring orbital modes group into a single physical level, recall the unconstrained spectral denominator for an orbital level $\ell$ and static polarization $\lambda$:
\begin{eqnarray*}
\Delta_{\ell,\lambda} = p_\tau^2 + p_z^2 + m_{0}^2 + \omega(2\ell+1) + \sigma_\lambda,
\label{eq:AppCGeneralDenominator}
\end{eqnarray*}
where the spin-magnetic eigenvalues $\sigma_\lambda$ are given by Eq.~(\ref{eq:SigmaEigenvalues}). Then, evaluating $\Delta_{\ell,\lambda}$ for each component of the multiplet reveals a perfect cancellation between the orbital shifts and the spin-field coupling:
\begin{eqnarray*}
\Delta_{l-1,T} = \Delta_{l-1,L} = \Delta_{l,-} = \Delta_{l-2,+} = p_\tau^2 + p_z^2 + m_{0}^2 + \omega(2l-1) \equiv \Delta_l.
\label{eq:AppCCommonDenominator}
\end{eqnarray*}
 In terms of the effective Euclidean momentum \(\bar p_\mu\) introduced in Eq.~(\ref{eq:PhysicalMomentum}), the common denominator takes the standard Proca obtained in Eq.~(\ref{eq:PhysicalDenominatorMomentum}).

\subsection{Physical Polarization States and Landau-Level Counting}

Let us consider Eq.~(\ref{eq:AppCConstraint}). The total number of physical degrees of freedom varies across the discrete Landau spectrum due to the algebraic truncation of the scalar Ritus basis ($E_p^{(\ell)} \equiv 0$ for $\ell < 0$). This restriction modifies the multiplet structure:

\begin{itemize}
    \item \textbf{The Exceptional Level $l=0$:} The components corresponding to $\ell = -1$ and $\ell = -2$ vanish. The multiplet reduces strictly to the isolated mode $c_-^{(0)}$. Since it does not couple to any other mode in the Lorenz relation~\eqref{eq:AppCConstraint}, it remains completely unconstrained. Its spectral denominator is $\Delta_0 = p_\tau^2 + p_z^2 + m_{0}^2 - \omega$, yielding exactly one physical polarization state: $\mathcal{P}_0 = 1$.
   
    \item \textbf{The Transitional Level $l=1$:} The component $c_+^{(-1)}$ vanishes, reducing the available amplitudes.
    Accordingly, 
    \begin{eqnarray*}
    i p_\tau c_T^{(0)} + \sqrt{\omega}\,c_-^{(1)} + i p_z c_L^{(0)} = 0.
    \end{eqnarray*}
    This single relation removes one degree of freedom from the three active amplitudes, leaving exactly two physical polarization states: $\mathcal{P}_1 = 2$.
    
    \item \textbf{Generic Levels $l \geq 2$:} All four amplitudes are present. The Lorenz constraint removes exactly one, consistently leaving three physical spin-one states ($\mathcal{P}_l = 3$, which satisfy the transversality condition $\bar{p}\cdot\varepsilon^{(r,l)}=0$ and obey the on-shell completeness relation.
\end{itemize}

\begin{table}[t]
\caption{Physical Proca modes at each physical Landau level.
The level $l=0$ is exceptional, while for $l\geq1$ the modes are
organized into multiplets of neighboring orbital Landau levels.
The Lorenz constraint removes one degree of freedom from the
corresponding multiplet.}
\label{tab:physical_modes}
\begin{tabular}{c|c|c|c}
Physical level $l$ &
Orbital content &
Lorenz constraint &
Physical d.o.f. \\ \hline

$0$ &
$c_-^{(0)}$ &
none &
$1$ \\

$1$ &
$c_T^{(0)},\,c_-^{(1)},\,c_L^{(0)}$ &
one &
$2$ \\

$l\geq2$ &
$c_T^{(l-1)},\,c_-^{(l)},\,
c_+^{(l-2)},\,c_L^{(l-1)}$ &
one &
$3$
\end{tabular}
\end{table}

\section{Vector Ritus Propagator and Mode Projections}\label{PhysicalSubspace}

To construct the coordinate-space representation of the physical modes, we introduce the projectors associated with the static polarization basis:
\begin{equation}
\Pi_{\mu\nu}^{(\lambda)} \equiv \epsilon_\mu^{(\lambda)} \epsilon_\nu^{(\lambda)*}, \qquad \lambda \in \{T,-,+, L\},
\label{eq:AppDStaticProjectors}
\end{equation}
which satisfy the completeness relation $\sum_\lambda \Pi_{\mu\nu}^{(\lambda)} = \delta_{\mu\nu}$. It is useful to combine the temporal ($T$) and longitudinal ($L$) projectors, which belong to the zero eigenvalue sector of the magnetic spin operator $\Sigma$, by defining
\begin{equation}
\Pi_{\mu\nu}^{(0)} \equiv \Pi_{\mu\nu}^{(T)} + \Pi_{\mu\nu}^{(L)}.
\label{eq:AppDZeroSpinProjector}
\end{equation}
The operators $\Pi^{(0)}$, $\Pi^{(-)}$, and $\Pi^{(+)}$ project onto the eigenspaces of $\Sigma$ corresponding to the eigenvalues $0$, $-2\omega$, and $+2\omega$, respectively. Consequently, they can be expressed explicitly in terms of the magnetic spin matrix as
\begin{equation}
\Pi_{\mu\nu}^{(0)} = \delta_{\mu\nu} - \frac{(\Sigma^2)_{\mu\nu}}{4\omega^2}, \qquad \Pi_{\mu\nu}^{(-)} = \frac{(\Sigma^2)_{\mu\nu}}{8\omega^2} - \frac{\Sigma_{\mu\nu}}{4\omega}, \qquad \Pi_{\mu\nu}^{(+)} = \frac{(\Sigma^2)_{\mu\nu}}{8\omega^2} + \frac{\Sigma_{\mu\nu}}{4\omega},
\label{eq:AppDSpectralProjectors}
\end{equation}
where $(\Sigma^2)_{\mu\nu} \equiv \Sigma_{\mu\alpha}\Sigma_{\alpha\nu}$. These spin projectors satisfy the algebraic relations:
\begin{equation}
\Pi_{\mu\nu}^{(0)} + \Pi_{\mu\nu}^{(-)} + \Pi_{\mu\nu}^{(+)} = \delta_{\mu\nu}, \qquad \Pi_{\mu\alpha}^{(a)} \Pi_{\alpha\nu}^{(b)} = \delta_{ab}\Pi_{\mu\nu}^{(a)}.
\label{eq:AppDProjectorAlgebra}
\end{equation}

The correlation between the spin projections and the precise orbital Landau levels required by Eq.~\eqref{eq:AppCConstraint} is entirely captured by the Ritus operator $\mathcal{R}_{\mu\nu}^{(l)}(u)$, defined as
\begin{equation}
\mathcal{R}_{\mu\nu}^{(l)}(u) = E_p^{(l-1)}(u)\Pi_{\mu\nu}^{(0)} + E_p^{(l)}(u)\Pi_{\mu\nu}^{(-)} + E_p^{(l-2)}(u)\Pi_{\mu\nu}^{(+)},
\label{eq:AppDRitusProjector}
\end{equation}
where any scalar Ritus function with a negative orbital index is understood to vanish. 

The physical vector Ritus modes $\mathcal{E}_\mu^{(r,l)}(u)$ are generated by contracting this operator with the independent physical polarizations $\varepsilon_\nu^{(r,l)}$:
\begin{equation}
{\mathcal{E}}_\mu^{(r,l)}(u) = \mathcal{R}_{\mu\nu}^{(l)}(u)\varepsilon_\nu^{(r,l)}.
\label{eq:AppDPhysicalModes}
\end{equation}
By substituting Eq.~\eqref{eq:AppDRitusProjector} into Eq.~\eqref{eq:AppDPhysicalModes}, the modes can be expressed directly in terms of the components:
\begin{equation}
{\mathcal{E}}_\mu^{(r,l)}(u) = E_p^{(l-1)}(u)\Pi_{\mu\nu}^{(0)}\varepsilon_\nu^{(r,l)} + E_p^{(l)}(u)\Pi_{\mu\nu}^{(-)}\varepsilon_\nu^{(r,l)} + E_p^{(l-2)}(u)\Pi_{\mu\nu}^{(+)}\varepsilon_\nu^{(r,l)}.
\label{eq:AppDPhysicalModeProjectors}
\end{equation}
Equations~\eqref{eq:AppDRitusProjector} and \eqref{eq:AppDPhysicalModeProjectors} make explicit the interplay between the orbital and spin degrees of freedom. Each projector isolates a definite eigenspace of the magnetic spin operator, while the corresponding scalar Ritus function carries the exact orbital shift ($l-1$, $l$, and $l-2$) precisely compensated by the magnetic spin eigenvalues of the $0$, $-$, and $+$ sectors, allowing all contributions to share the same unified physical Landau level $l$.

This construction is directly analogous to the spin projector representation employed in Ref.~\cite{Sanchez}, where the vector Ritus eigenfunctions are expressed as scalar magnetic eigenfunctions multiplied by the corresponding spin projectors.

\section{Operator relation for the $R_\xi$ propagator}
\label{app:RxiOperatorProof}

The relation between the gauge-fixed and complete-space
Green's functions can be obtained directly from their
corresponding differential operators. From
Eq.~\eqref{eq:RxiOperator}, we have
\begin{equation}
\mathcal K_{\mu\nu}^{(\xi)}
=
\mathcal K_{\mu\nu}^{(1)}
+
\left(1-\frac{1}{\xi}\right)D_\mu D_\nu,
\end{equation}
where $\mathcal K^{(1)}$ is the operator associated
with the complete-space Green's function introduced
in Sec.~\ref{subsec:completevecspa}.

Using the identity
\begin{equation}
\mathcal K_{\mu\alpha}^{(\xi)}D_\alpha
=
\frac{1}{\xi}
D_\mu(-D^2+\xi m_0^2),
\end{equation}
obtained in Eq.~\eqref{eq:RxiGradientIdentity},
the action of the gauge-fixed operator on
Eq.~\eqref{eq:RxiFullRelation} gives
\begin{equation}
\begin{aligned}
\mathcal K_{\mu\alpha}^{(\xi)}
G_{\alpha\nu}^{(\xi)}
={}&
\delta_{\mu\nu}\delta^{(4)}(u-u')
\\
&+
\left(1-\frac{1}{\xi}\right)
D_\mu D_\alpha G_{\alpha\nu}^{\mathrm{full}}
\\
&-
\frac{\xi-1}{\xi}
D_\mu D_\alpha G_{\alpha\nu}^{\mathrm{full}}
\\
={}&
\delta_{\mu\nu}\delta^{(4)}(u-u').
\end{aligned}
\end{equation}
Thus, Eq.~\eqref{eq:RxiFullRelation} satisfies
the defining Green-function equation
\eqref{eq:RxiGreenEquation}, establishing the
relation between the two propagators.

Furthermore, the unitary-gauge limit can be obtained
from the inverse scalar operator
$(-D^2+\xi m_0^2)^{-1}$ in
Eq.~\eqref{eq:RxiFullRelation}.
Factoring out $\xi m_0^2$, we find
\begin{equation}
(\xi-1)(-D^2+\xi m_0^2)^{-1}
=
\frac{\xi-1}{\xi m_0^2}
\left(1-\frac{D^2}{\xi m_0^2}\right)^{-1}.
\end{equation}
For fixed eigenvalues of $-D^2$, the operator in
parentheses approaches the identity as
$\xi\to\infty$, yielding
\begin{equation}
\lim_{\xi\to\infty}
(\xi-1)(-D^2+\xi m_0^2)^{-1}
=
\frac{1}{m_0^2}.
\end{equation}
Substituting this result into
Eq.~\eqref{eq:RxiFullRelation}, we obtain
\begin{equation}
G_{\mu\nu}^{\mathrm{phys}}(u,u')
=
\left(
\delta_{\mu\alpha}
-\frac{D_\mu D_\alpha}{m_0^2}
\right)
G_{\alpha\nu}^{\mathrm{full}}(u,u'),
\end{equation}
which reproduces Eq.~\eqref{eq:physical_full_crosscheck} and establishes the consistency of the arbitrary-$\xi$
construction with the physical Proca propagator.

\end{document}